\documentclass[aps,prl,reprint,superscriptaddress, longbibliography]{revtex4-2}

\usepackage{blindtext}
\usepackage{graphicx}
\usepackage{tikz}
\usepackage{amsfonts}
\usepackage{amssymb}
\usepackage{mathrsfs}
\usepackage{amsmath}
\usepackage{mdframed}
\usepackage{bbold}
\usepackage{physics}
\usepackage[caption=false]{subfig}
\usepackage{float} 
\usepackage{xcolor}
\usepackage[export]{adjustbox}
\usepackage{mathtools}
\usepackage{empheq}
\usepackage[most]{tcolorbox}
\usepackage{soul}

\definecolor{eqshade}{gray}{0.96}
\definecolor{eqborder}{gray}{0.60}

\newmdenv[
  frametitlerule=false,
  frametitlealignment=\raggedleft,  %
]{eqframe}

\newtcolorbox{wideeqbox}{
  enhanced,
  colback=eqshade,
  colframe=eqborder,
  boxrule=0.5pt,
  arc=1pt,
  boxsep=0pt,
  left=4pt,
  right=4pt,
  top=5pt,
  bottom=5pt,
  width=\linewidth
}

\definecolor{dodgerblue}{HTML}{1E90FF}
\definecolor{lightdodgerblue}{HTML}{4dbff7}
\usepackage[colorlinks=true,citecolor=dodgerblue,linkcolor=dodgerblue,urlcolor=dodgerblue,pdftitle={Absence of exponential dephasing in two-dimensional diffusive quantum systems}]{hyperref}

\renewcommand{\l}{\left(}
\renewcommand{\r}{\right)}
\newcommand{\lb}{\left[}
\newcommand{\rb}{\right]}
\newcommand{\lcb}{\left\{ }
\newcommand{\rcb}{\right\} }
\newcommand{\lv}{\left|}
\newcommand{\rv}{\right|}
\newcommand{\mbf}[1]{\mathbf{\mathrel{#1}}}
\newcommand{\mc}[1]{\mathcal{\mathrel{#1}}}

\newcommand{\pX}{\mathbf{X}}
\newcommand{\pY}{\mathbf{Y}}
\newcommand{\pZ}{\mathbf{Z}}

\newcommand{\dbar}{\mathchar'26\mkern-12mu d}
\newcommand{\that}[1]{\hat{\tilde{#1}}}
\renewcommand{\tr}[1]{\, {\rm Tr} \left[ \mathrel{#1} \right] }

\newcommand{\mbs}[1]{\boldsymbol{#1}}

\newcommand{\expect}[1]{\underset{#1}{\mathbb{E}}}

\newcommand{\appref}[1]{\hyperref[#1]{Appendix~\ref*{#1}}}
\makeatletter
\newif\if@inappendix
\@inappendixfalse
\def\@appendixTOCsentinel{%
  \@inappendixtrue
  \if@SMonly\else\vspace{8pt}\fi
}
\newif\if@SMonly \@SMonlyfalse   %
\newif\if@inSM   \@inSMfalse     %
\def\@SMTOCsentinel{\@inSMtrue\@inappendixfalse}
\newcommand{\SMtableofcontents}{%
  \addtocontents{toc}{\protect\@SMTOCsentinel}%
  \begingroup\@SMonlytrue\@inSMfalse\tableofcontents\endgroup
}
\let\revtex@appendix\appendix
\renewcommand{\appendix}{%
  \revtex@appendix
  \addtocontents{toc}{\protect\@appendixTOCsentinel}%
}
\AtBeginDocument{%
  \let\orig@contentsline\contentsline
  \def\contentsline#1#2#3#4{%
    \def\@tempa{#1}%
    \@tempswatrue
    \if@SMonly\if@inSM\else\@tempswafalse\fi\fi %
    \if@tempswa
      \if@inappendix
        \ifx\@tempa\@subsectionstring
        \else
          \nointerlineskip\vspace{-5pt}%
          \orig@contentsline{#1}{#2}{#3}{#4}%
        \fi
      \else
        \orig@contentsline{#1}{#2}{#3}{#4}%
      \fi
    \fi
  }%
  \def\@subsectionstring{subsection}%
}
\makeatother

\begin{document}

\title{Absence of exponential dephasing in two-dimensional diffusive quantum systems}

\author{J. Alexander Jacoby}
\affiliation{Department of Physics, Princeton University, Princeton, New Jersey 08544, USA}

\author{Curt von Keyserlingk}
\affiliation{Rudolf Peierls Centre for Theoretical Physics, Physics Department, University of Oxford, Parks Road, Oxford OX1 3PU, United Kingdom}

\author{Sarang Gopalakrishnan}
\affiliation{Department of Electrical and Computer Engineering,
Princeton University, Princeton, NJ 08544, USA}

\author{Ewan McCulloch}
\affiliation{Laboratoire de Physique de l'École Normale Supérieure, CNRS, ENS \& Université PSL; 24 rue Lhomond, 75005 Paris, France}

\begin{abstract}
    How effectively can a chaotic many-body system act as a thermal bath? We investigate this question in two spatial dimensions by coupling a single spin to a chaotic diffusive quantum system (the bath). For charge-conserving random unitary circuits, we argue that the bath cannot thermalize the spin exponentially quickly: the approach to local thermal equilibrium is sub-exponential in time. 
    More precisely, we show that the circuit-averaged squared trace-norm distance between the reduced density matrix of the single spin and the thermal state is bounded from below by $\exp[-O(t/\log t)]$.
    This logarithmic suppression of relaxation arises from the marginal recurrence of random walks in two dimensions. Our analysis also establishes the exact leading large deviation asymptotics of the target survival probability in the two-dimensional symmetric exclusion process. 
    Finally, we discuss the implications of our results for the ability of the bath to thermalize its own subsystems and for the decay of local correlation functions within the bath itself.

\end{abstract}

\maketitle

{
\textbf{\textit{Introduction.}}---Chaotic quantum systems are expected to thermalize, even in isolation \cite{Deutsch_91,Srednicki_1994,Rigol_08,Dalessio2016,mori2018thermalization}. %
Small subsystems thermalize as initially local information becomes encoded in increasingly complex and nonlocal correlations that cannot be recovered from measurements on the subsystem alone. In this sense, a chaotic quantum system acts as its own thermal bath~\cite{BAA_06,nandkishore2015many,Hosur2016}.

Local equilibration is conventionally expected to occur on a non-universal, microscopic relaxation timescale~\cite{prosen2002ruelle,Prosen_2004,Nahum_22,Mori_24,Znidaric_2024,SpectralGaps,Zhang_2025,Yoshimura_2025}, after which the reduced density matrix of a small subsystem is maximally mixed subject to the local values of conserved densities. This timescale is distinct from the much longer timescales on which the conserved densities themselves equilibrate~\cite{forster2018hydrodynamic,spohn2012large,PhysRevA.89.053608,matthies2024thermalization,Khemani_2018,Rakovszky2018,McCulloch2023,joshi2022observing,wei2022quantum,rosenberg2023dynamics,wienand2023emergence}.

This conventional expectation breaks down in one dimension: in diffusive quantum systems, all local correlations decay subexponentially in time, subject to the existence of a charge vacuum state (a zero-entropy charge sector), as is the case in magnetization-conserving spin-$S$ systems~\cite{StretchedExp,McCulloch26_2}. The origin of this anomalously slow relaxation is the presence of low-entropy ``voids''---nearly polarized regions---within which dephasing through many-body collisions is suppressed (similar rare fluctuations govern the growth of higher R\'enyi entanglement entropies~\cite{PhysRevLett.122.250602,2019arXiv190200977H,Huang_2020,lastres_26}). In diffusive systems, these voids relax slowly, through diffusion. Naive power counting identifies two dimensions as the marginal case, in which the contribution from these rare fluctuations competes with conventional exponential relaxation.

How effectively, then, can a two-dimensional diffusive quantum system act as its own thermal bath? The ability of a many-body system to thermalize its own subsystems is intimately related to its ability to thermalize another quantum system with which it is in local contact. Indeed, the latter can itself be regarded as a subsystem of a larger isolated quantum system.

We investigate this question in a simple impurity model: a single spin (the system) coupled to one site of a chaotic two-dimensional many-body system (the bath). 
For the bath, we choose a minimal model of diffusive quantum dynamics: a charge-conserving random unitary circuit \cite{von_Keyserlingk_2018,Khemani_2018,Rakovszky2018,Nahum_18,Fisher2022}. Since we are interested in relaxation to local equilibrium rather than the equilibration of conserved densities, we choose a system-bath coupling that does not exchange charge: a simple Ising $ZZ$ interaction. We initialize the system spin as an eigenstate of the Pauli $X$ operator and characterize its thermalization by the distance of its reduced density matrix $\rho$ from the thermal state, $|C(t)|=\|\rho(t)-\mathbb 1/2\|_1$.

We argue that the bath cannot thermalize the system exponentially quickly: the circuit-averaged squared distance from thermal equilibrium, $\overline{|C(t)|^2}$, is bounded from below by $\exp[-O(t/\log t)]$. This logarithmic suppression of relaxation arises from the marginal recurrence of random walks in two spatial dimensions. 
We obtain our bound on $\overline{|C(t)|^2}$ by relating it to the survival probability of a stationary target in the symmetric simple exclusion process, for which we rigorously establish the exact leading large deviation asymptotics. Our new lower bound matches an existing rigorous upper bound~\cite{Chang_04,Landim_2017}, confirming a previous prediction of macroscopic fluctuation theory~\cite{Meerson_2014}.
Finally, we argue that the same physical mechanism leads to anomalously slow relaxation to local equilibrium within the bath itself, and in particular to the logarithmic suppression of the decay of transverse spin autocorrelation functions in two-dimensional diffusive quantum systems.

}

\begin{figure}[t]
    \centering
    \includegraphics[width=0.8\linewidth]{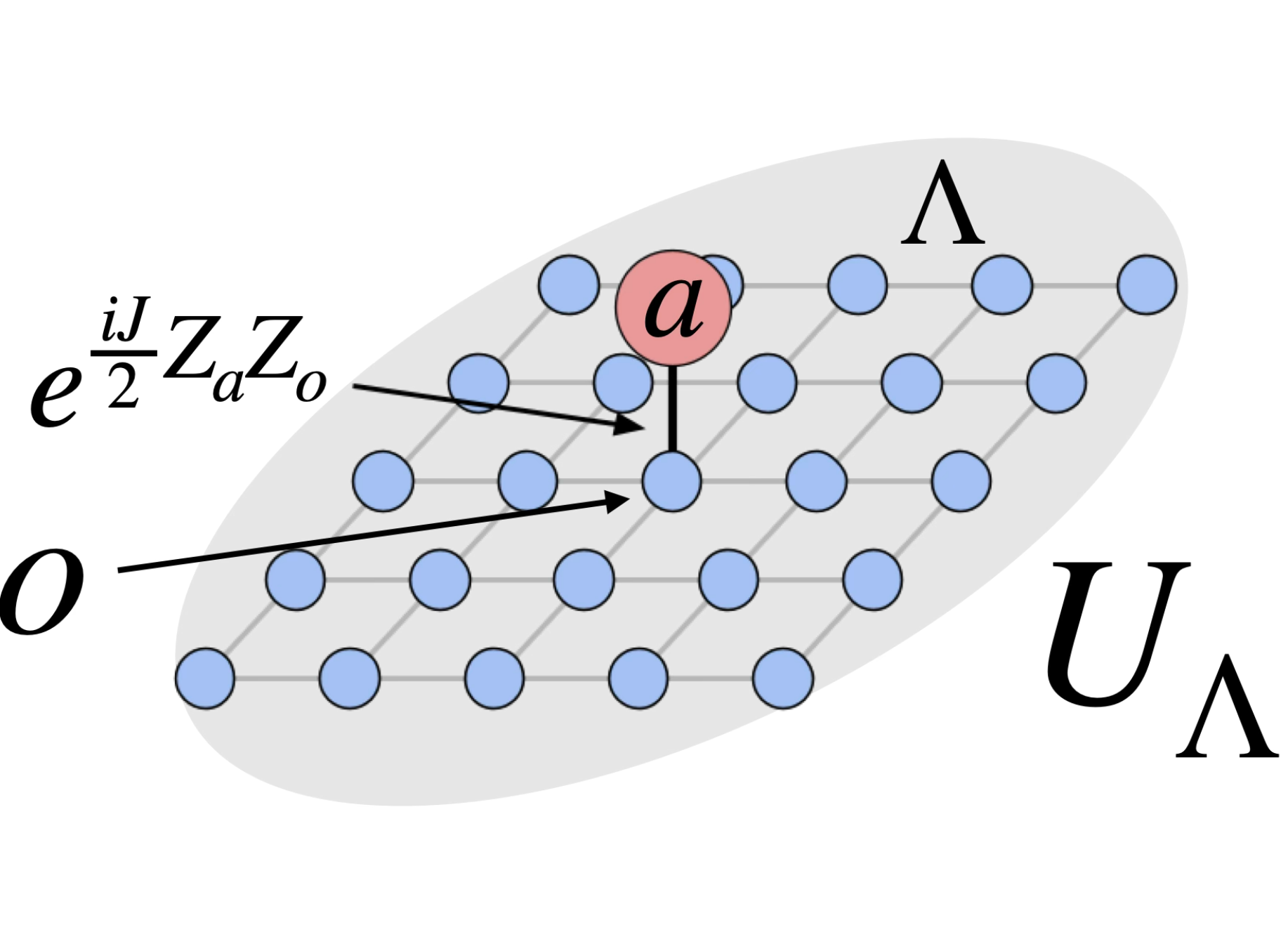}
    \vspace{-6mm}
    \caption{\textbf{Thermalization by a diffusive bath.} A bath of spins on a two-dimensional lattice $\Lambda$ undergoes charge-conserving unitary dynamics $U_\Lambda$. A single spin (the system), $a$, initialized in the $\ket{+x}$ state, is coupled to the origin, $o$, through an Ising $ZZ$ interaction. Relaxation to local equilibrium is diagnosed by measurements of $X_a$ and $Y_a$ at time $t$.}
    \label{fig:dephasing_plane}
\end{figure}

{
\textbf{\textit{Impurity model.}}---The bath consists of spin-$1/2$ degrees of freedom on a two-dimensional lattice $\Lambda$, evolving under local unitary dynamics, where $X_\mbf{x}$, $Y_\mbf{x}$ and $Z_\mbf{x}$ denote Pauli operators on site $\mbf{x}\in \Lambda$. The system spin, labelled $a$, is coupled to a single site of the bath, which we take to be the origin, $o$ (Fig.~\ref{fig:dephasing_plane}). The system is initialized in the $\ket{+x}$ state. While the bath may be prepared in an arbitrary initial state, for simplicity we consider initial product states with the Bloch vector of each spin lying in the $XY$ plane (we also allow mixed states). The significance of this choice is that the initial charge statistics of the bath are already thermal, corresponding to infinite temperature at half filling. For example, one may simply initialize every spin in the $\ket{+x}$ state.

The system-bath coupling takes the form of an Ising interaction. Specifically, we intersperse the unitary dynamics of the bath with applications of the two-spin gate
\begin{equation}
    U_{ao}(J)=\exp\left(iJ Z_aZ_o/2\right),
    \label{eq:probe_gate}
\end{equation}
which rotates the phase of the system spin in the $XY$ plane conditioned on the charge at the origin \cite{Levitov1993,Levitov_96}.
Under generic bath dynamics, the local charge at the origin fluctuates. Associated with each possible history of this charge is a different accumulated phase rotation of the system spin. Destructive interference between contributions with different accumulated phases leads to dephasing of the system spin.

Since the system-bath coupling preserves the initially equal populations of the two charge states, the thermal state of the system is $\mathbb{1}/2$ and its Bloch vector remains in the $XY$ plane throughout the evolution. The Bloch vector is therefore entirely specified by the complex coherence
\begin{equation}
    C(t)=\langle X_a(t)\rangle+i\langle Y_a(t)\rangle.
    \label{eq:probe_coherence}
\end{equation}
Its magnitude $|C(t)|$ is both the length of the Bloch vector and the trace-norm distance from thermal equilibrium, with $|C(0)|=1$ for the initially fully coherent state and $|C(t)|=0$ corresponding to complete thermalization.

To relate the relaxation of the system spin to charge fluctuations in the bath, we decompose the unitary evolution $U_{\Lambda}$  of the bath into trajectories with definite histories of the local charge at the origin. We denote by $\mathcal{C}$ the bath's unitary dynamics and the application times of the system-bath gates, and by $\mathbf{J}=(J_1,\ldots,J_N)$ the rotation angles of the $N$ system-bath gates applied up to time $t$.

Let $V_j$ denote the unitary evolution of the bath between the $(j-1)$th and $j$th system-bath gates, with $V_{N+1}$ denoting the evolution after the final system-bath gate up to time $t$. For a given pure initial state $\ket{\psi_0}$ of the bath, we define the unnormalized trajectory states
\begin{equation}
    \ket{\psi_{\boldsymbol{\sigma}}(t)}
    = V_{N+1}\pi_o^{\sigma_N}V_N\cdots
    \pi_o^{\sigma_1}V_1\ket{\psi_0},
    \label{eq:trajectory_state}
\end{equation}
where $\pi_o^\sigma=(\mathbb{1}+\sigma Z_o)/2$ projects onto a definite local charge, and $\boldsymbol{\sigma}=(\sigma_1,\ldots,\sigma_N)$, with $\sigma_j=\pm1$, specifies a history of the local charge at the origin.

In the absence of the system-bath coupling, the state of the bath at time $t$ is simply $\ket{\psi(t)}=\sum_{\boldsymbol{\sigma}}\ket{\psi_{\boldsymbol{\sigma}}(t)}$. In the presence of the coupling, each trajectory is accompanied by a history-dependent phase rotation of the system spin, such that the joint state of the system and bath becomes
\begin{equation}
    \ket{\Psi(t)}
    =\sum_{\boldsymbol{\sigma}}
    \ket{\psi_{\boldsymbol{\sigma}}(t)}
    \otimes e^{i\phi_{\boldsymbol{\sigma}}Z_a/2}\ket{+x}_a,
    \label{eq:joint_state}
\end{equation}
where $\phi_{\boldsymbol{\sigma}}=\sum_j J_j\sigma_j$ is the accumulated phase associated with the charge history $\boldsymbol{\sigma}$.

Tracing out the bath, we obtain
\begin{equation}
    C(t)=\sum_{\boldsymbol{\sigma},\boldsymbol{\sigma}'}
    A_{\mathcal C}(\boldsymbol{\sigma},\boldsymbol{\sigma}')
    e^{-i(\phi_{\boldsymbol{\sigma}}+
    \phi_{\boldsymbol{\sigma}'})/2},
    \label{eq:coherence_histories}
\end{equation}
where $A_{\mathcal C}(\boldsymbol{\sigma},\boldsymbol{\sigma}')=\bra{\psi_{\boldsymbol{\sigma}'}(t)}\ket{\psi_{\boldsymbol{\sigma}}(t)}$ accounts for the interference between different charge histories. This procedure mirrors the Feynman--Vernon or influence functional approach to impurity problems~\cite{FeynmanVernon1963,MCB09,Sonner2021,Lerose2021,Foligno23,Vilkoviskiy26,Thoenniss_23,Thoenniss_25}.

The diagonal contributions,
\begin{equation}
    P_{\mathcal C}(\boldsymbol{\sigma})
    =\bra{\psi_{\boldsymbol{\sigma}}(t)}
    \ket{\psi_{\boldsymbol{\sigma}}(t)},
\end{equation}
have a simple probabilistic interpretation: they are the probabilities of observing the sequence of outcomes $\boldsymbol{\sigma}$ if the local charge of the bath at the origin were measured at each of the system-bath gate times. The expressions for $C(t)$ and $P_{\mathcal C}(\boldsymbol{\sigma})$ generalize directly to mixed initial states of the bath by linearity in the density matrix.
}

{
\textbf{\textit{Thermalization by a diffusive bath.}}---Consider first chaotic bath dynamics without conservation laws, for which the local charge at the origin decorrelates on an $O(1)$ timescale~\cite{Prosen_2004,Nahum_22}. The system spin therefore samples $N\sim t$ effectively independent charge fluctuations. The $2^N$ possible charge histories have comparable probabilities, $P_{\mathcal C}(\boldsymbol{\sigma})\sim 2^{-N}$. Summing $2^N$ random phases with amplitudes of order $2^{-N}$ gives $|C(t)|^2$ of order $2^{-N}$, yielding exponentially fast thermalization.
}

In the presence of a conserved, diffusive charge, however, the local charge retains a memory of its past. A local charge fluctuation relaxes diffusively, giving rise to temporal correlations that decay as $t^{-d/2}$ in $d$ spatial dimensions~\cite{forster2018hydrodynamic,spohn2012large}. In one and two spatial dimensions, where random walks are recurrent, these correlations are nonintegrable in time. We therefore expect the above picture of dephasing in terms of independent local charge fluctuations to break down.

We model the bath dynamics using $U(1)$-conserving random unitary circuits~\cite{Khemani_2018,Rakovszky2018,McCulloch2023}. Two-qubit gates, drawn independently from the Haar measure on unitaries conserving the total charge $Q=\sum_{\mbf{x}\in\Lambda}Z_\mbf{x}$, are applied to each nearest-neighbor bond at Poisson rate $2$, setting the charge diffusion constant to $D=1$. The system-bath Ising couplings [Eq.~\eqref{eq:probe_gate}] are applied at Poisson rate $\lambda$, with rotation angles $J$ drawn independently and uniformly from $[0,2\pi)$.

We consider the circuit-averaged squared distance from thermal equilibrium, $\overline{|C(t)|^2}$, where the overline denotes an average over both the bath and system-bath gates and their associated Poisson clocks.

Our main result is a rigorous lower bound on the mean squared distance from thermal equilibrium of the system spin,
\begin{equation}
    \overline{|C(t)|^2}
    \geq
    \exp\left[-\left(\frac{\pi^3}{2}+o(1)\right)
    \frac{t}{\log t}\right],
    \label{eq:main_bound}
\end{equation}
as $t\to\infty$ for any fixed $\lambda>0$, in the thermodynamic limit. In one spatial dimension, our approach yields a bound of the form $\overline{|C(t)|^2}\geq\exp[-O(\sqrt{t})]$, in line with recent results for single-particle Green's functions in $U(1)$-conserving random unitary circuits~\cite{StretchedExp,McCulloch26_2}. Despite the chaotic bath, the mean squared distance from thermal equilibrium decays subexponentially in both one and two spatial dimensions.

\textbf{\textit{Mapping to a classical survival problem.}}---
To establish the bound in Eq.~\eqref{eq:main_bound}, we return to the trajectory decomposition in Eq.~\eqref{eq:coherence_histories}. Grouping contributions with the same $\mathbf{s}=\boldsymbol{\sigma}+\boldsymbol{\sigma}'$, and using the orthogonality of their phase factors, $\mathbb E_{\mathbf J}[e^{-i\mathbf J\cdot(\mathbf{s}-\mathbf{s}')/2}]=\delta_{\mathbf{s},\mathbf{s}'}$, we obtain
\begin{equation}
    \mathbb{E}_{\mathbf J}|C(t)|^2
    =\sum_{\mathbf{s}}\bigg|
    \sum_{\boldsymbol{\sigma}+\boldsymbol{\sigma}'=\mathbf{s}}
    A_{\mathcal C}(\boldsymbol{\sigma},\boldsymbol{\sigma}')
    \bigg|^2.
    \label{eq:phase_average}
\end{equation}
Since every term is nonnegative, we obtain a lower bound by restricting the sum to $\mathbf{s}$ with $s_j=\pm2$ for all $j$. For these $\mathbf{s}$, the inner sum contains only a single contribution, with $\boldsymbol{\sigma}=\boldsymbol{\sigma}'=\mathbf{s}/2$. Hence,
\begin{equation}
    \mathbb{E}_{\mathbf J}|C(t)|^2
    \geq \sum_{\boldsymbol{\sigma}}
    P_{\mathcal C}(\boldsymbol{\sigma})^2.
    \label{eq:diagonal_bound}
\end{equation}
This sum is itself bounded from below by any single term. To establish the bound in Eq.~\eqref{eq:main_bound}, we focus on the history $\boldsymbol{\sigma}_\uparrow=(+1,\ldots,+1)$. Averaging over circuits $\mathcal C$ and applying Jensen's inequality, we obtain
\begin{equation}
    \overline{|C(t)|^2}
    \geq \mathbb{E}_{\mathcal C}
    [P_{\mathcal C}(\boldsymbol{\sigma}_\uparrow)^2]
    \geq \left(\mathbb{E}_{\mathcal C}
    [P_{\mathcal C}(\boldsymbol{\sigma}_\uparrow)]\right)^2.
    \label{eq:survival_bound}
\end{equation}
Thus, to bound the mean squared distance from thermal equilibrium, we need only compute the circuit-averaged probability of the ``all up'' history, $\mathbb E_{\mathcal C}[P_{\mathcal C}(\boldsymbol{\sigma}_\uparrow)]$. The former is a two-copy quantity in the Haar average, whereas the latter is a single-copy quantity whose ensemble-averaged dynamics are particularly simple.

To evaluate the right-hand side of Eq.~\eqref{eq:survival_bound}, we exploit the Haar randomness of the bulk gates. In the occupation basis, each Haar-averaged gate exchanges the occupations of its two sites with probability $1/2$~\cite{Khemani_2018,Rakovszky2018,McCulloch2023}. Since the gates are applied at Poisson rate $2$ on each bond, the averaged population dynamics are precisely those of the continuous-time symmetric simple exclusion process (SSEP) with unit exchange rate (see End Matter).

Since the averaged dynamics of the populations are independent of the off-diagonal elements of the initial density matrix, all of the initial product states introduced above (with single-qubit Bloch vectors lying in the $XY$ plane) correspond to the same initial conditions for the SSEP: independent occupations with probability $1/2$ at each site, i.e., the equilibrium distribution at half filling.

Identifying down spins with particles, $\mathbb E_{\mathcal C}[P_{\mathcal C}(\boldsymbol{\sigma}_\uparrow)]$ is the probability that the origin remains unoccupied at every firing of the system-bath coupling's Poisson clock. This is equivalent to a target survival problem in the SSEP~\cite{Meerson_2014,Grabsch}, in which a stationary target at the origin is destroyed at rate $\lambda$ whenever its site is occupied by a particle. Denoting the survival probability of the target by $\mathcal P(t)$, Eq.~\eqref{eq:survival_bound} becomes
\begin{equation}
    \overline{|C(t)|^2}\geq\mathcal P(t)^2.
    \label{eq:classical_survival_bound}
\end{equation}

\textbf{\textit{Target survival.}}---To understand the physical mechanism responsible for the slow decay of $\mathcal P(t)$, we use the stirring representation~\cite{Harris1972,LiggettBook}, a well-known generalization of SSEP in which each lattice site initially contains a distinguishable coin, independently assigned a value of $0$ (empty) or $1$ (occupied) with equal probability. Whenever a bond's Poisson clock fires, the two coins are exchanged. Each coin thus executes an unbiased random walk. We recover SSEP exactly upon ignoring the distinguishable labels of the coins and retaining only their values ($0$ or $1$).

Target survival requires that every coin found at the origin upon firing of the system spin's Poisson clock has the value $0$. Crucially, a given coin may return to the origin many times, but its value can only be sampled once (upon the first visit to the origin when the system-bath coupling's clock fires). Denoting by $\mathcal N(t)$ the number of distinct coins sampled by time $t$, we therefore have
\begin{equation}
    \mathcal P(t)
    =\mathbb E_S \,2^{-\mathcal N(t)}
    \geq 2^{-\mathbb E_S[\mathcal N(t)]},
    \label{eq:stirring_bound}
\end{equation}
where $\mathbb E_S$ denotes an average over the stirring dynamics and the system-bath coupling's Poisson clock; the inequality follows from Jensen's inequality (see also Ref.~\cite{Arratia}). 

Let $n(\mbf{x},\tau)$ denote the mean density of sampled coins at site $\mbf{x}$ at time $\tau \leq t$. Individual coins perform unbiased random walks, while previously unsampled coins become sampled at rate $\lambda$ when they occupy the origin. Consequently, the density of sampled coins obeys the exact and deterministic linear reaction-diffusion equation~\cite{Mobilia2003,Krapivsky2012},
\begin{equation}
    \partial_\tau n(\mbf{x},\tau)
    =\Delta n(\mbf{x},\tau)
    +\lambda[1-n(\mbf{0},\tau)]\delta_{\mbf{x},\mbf{0}},
    \label{eq:lattice_rd}
\end{equation}
with initial condition $n(\mbf{x},0)=0$. Here $\Delta$ is the lattice Laplacian. The recurrence of individual coins leads to a buildup of sampled coins (and therefore depletion of fresh coins) around the origin, progressively suppressing the rate at which new coins are sampled.

Define the rate of sampling new coins, $j(\tau)=\frac{d}{d\tau}\mathbb E_S[\mathcal N(\tau)] =\lambda[1-n(\mbf{0},\tau)]$. Using the free diffusion kernel $G_0(\mbf{x}-\mbf{y};\tau)$, we can express the solution of Eq.~\eqref{eq:lattice_rd} as $n(\mbf{x},\tau)=\int_0^\tau d \tau'\,G_0(\mbf{x};\tau-\tau')j(\tau')$. Evaluating this expression at the origin gives the integral equation
\begin{equation}
    j(\tau)=\lambda-\lambda\int_0^\tau d\tau'\,
    G_0(\mbf{0};\tau-\tau')j(\tau'),
    \label{eq:volterra}
\end{equation}
where $G_0(\mbf{0};\tau)$ is simply the return probability of a random walk. The rate of sampling new coins is suppressed by the return of previously sampled coins to the origin.

Taking the Laplace transform gives $\hat{j}(s)=\lambda s^{-1}[1+\lambda\hat G_0(\mbf{0};s)]^{-1}$. In two dimensions, the return probability decays as $G_0(\mbf{0};\tau)\sim (4\pi \tau)^{-1}$, such that $\hat G_0(\mbf{0};s)\sim (4\pi)^{-1}\log(1/s)$ for small $s$. 
Consequently, for any fixed $\lambda>0$, the Laplace transform of $\mathbb E_S[\mathcal N(t)]$ behaves as $\hat j(s)/s\sim 4\pi/[s^2\log(1/s)]$ for small $s$, yielding $\mathbb E_S[\mathcal N(t)]\sim 4\pi t/\log t$~\cite{Krapivsky2012} (see Supplemental Material).
Combining Eqs.~\eqref{eq:classical_survival_bound} and \eqref{eq:stirring_bound}, we obtain
\begin{equation}
    \overline{|C(t)|^2}
    \geq\exp\bigg[-(8\pi\log 2+o(1))
    \frac{t}{\log t}\bigg].
    \label{eq:elementary_bound}
\end{equation}
Similarly, in one spatial dimension, the return probability decays as $\tau^{-1/2}$, giving $\mathbb E_S[\mathcal N(t)]=O(\sqrt{t})$ and hence $\overline{|C(t)|^2}\geq\exp\big[-O(\sqrt{t})\big]$.

Notably, the leading asymptotic form of these bounds is independent of the microscopic rate $\lambda$ of the system-bath gates. The rate-limiting process is the diffusive supply of previously unsampled coins to the origin, rather than the microscopic rate of the system-bath coupling.

The coefficient in the exponent of the bound in Eq.~\eqref{eq:elementary_bound} can be improved.
Rather than applying Jensen's inequality directly to the number of sampled coins in Eq.~\eqref{eq:stirring_bound}, we can introduce a variational trial state and optimize the resulting bound on the survival probability, balancing the probability cost of initially depleting the vicinity of the origin of particles against the dynamical cost of sustaining this depletion.
This calculation, presented in the End Matter, yields $\log\mathcal P(t)\geq -\left({\pi^3}/{4}+o(1)\right){t}/{\log t}$, from which our main result, Eq.~\eqref{eq:main_bound}, follows.

Recall that $\mathcal P(t)$ is the survival probability of a stationary target in the SSEP. A matching asymptotic upper bound on this probability follows from previous results on occupation-time large deviations in the SSEP~\cite{Chang_04,Landim_2017} (see Supplemental Material).
Together with our variational lower bound, this establishes the exact leading asymptotic behavior
\begin{equation}
    -\log\mathcal P(t)\sim
    \frac{\pi^3}{4}\frac{t}{\log t},
\end{equation}
in agreement with the prediction of macroscopic fluctuation theory~\cite{Meerson_2014,Bertini_2015,Derrida_2025}.

\textbf{\textit{Tightness and correlation functions.}}---While our bound on the classical target survival probability is asymptotically tight, the tightness of our quantum bound remains an open question.

The circuit-averaged, squared coherence $\overline{|C(t)|^2}$ can be mapped onto a two-replica statistical mechanics model, which includes both correlated hops on the two replicas, and the creation and annihilation of pairs of coherences \cite{Rakovszky2018,Khemani_2018,von_Keyserlingk_2022}. 
In one spatial dimension, we previously argued that these processes generate higher-gradient corrections to the classical hydrodynamic description~\cite{StretchedExp,McCulloch26_2}. Evaluating these corrections on the optimal density profile in two dimensions, we find that they are suppressed by additional inverse powers of $\log t$ (see Supplemental Material). This suggests that the classical target survival problem also captures the leading asymptotic behavior of the quantum coherence.

Furthermore, we expect the same logarithmic suppression of dephasing to govern transverse-spin correlations within the bath itself. A local quantum coherence, represented by a spin-raising operator $\sigma^+_x$, is dephased by fluctuations of the surrounding charge density, just as in the impurity problem. An important distinction is that the coherence can also propagate through the bath. However, motion away from the center of a charge-depleted region incurs an additional dephasing cost, and we therefore expect the coherence to bind to its own charge-depleted region, forming a polaron~\cite{McCulloch26_2}.

In one dimension, we previously found that the leading decay of local quantum coherence is governed by stationary target survival~\cite{McCulloch26_2}. In two dimensions, a Feynman-type polaron variational calculation~\cite{Feynman1955,FeynmanPolarCrystal} (see Supplemental Material) yields a localization length of order $\log t$ (see also Ref.~\cite{BlytheBray2003}), much smaller than the diffusive lengthscale $\sqrt{t}$ of the charge-depleted region. We therefore expect local equilibration within the bath to exhibit the same logarithmic suppression as in our impurity model.

Weak depolarizing noise at rate $\gamma$ cuts off random walk recurrence at timescale $\gamma^{-1}$, yielding a relaxation timescale that diverges at least as $\log(1/\gamma)$ (see Supplemental Material). Since Ruelle--Pollicott resonances can be extracted in the weak-dissipation limit~\cite{prosen2002ruelle,Prosen_2004,Mori_24,SpectralGaps,Zhang_2025,Yoshimura_2025,Duh2026}, our arguments point to the absence of gapped resonances governing local equilibration in two-dimensional diffusive quantum systems with inert charge sectors.

{
\textbf{\textit{Discussion.}}---In this work, we investigated the ability of a two-dimensional diffusive quantum system to act as a thermal bath. For magnetization-conserving random unitary circuits, we established a rigorous lower bound of the form $\exp[-O(t/\log t)]$ on the circuit-averaged squared distance of a locally coupled spin from thermal equilibrium. Our bound follows from a mapping to a classical target survival problem, for which we also determined the exact leading large deviation asymptotics. 
Since density and current fluctuations in typical circuit realizations are expected to become universal in the diffusive scaling limit, as they do in one dimension~\cite{McCulloch2023,McCulloch2026_3}, we expect the large deviation cost of sustaining a charge void to be universal as well. Diffusion-limited dephasing should therefore give rise to subexponential thermalization also in typical circuit realizations.

An open question concerns translation-invariant Hamiltonian and Floquet systems, in which single excitations generically propagate ballistically, leading to a divergence of the diffusion constant at low charge densities~\cite{StretchedExp,McCulloch26_2}. Whether diffusion-limited dephasing still gives rise to subexponential thermalization in such systems in two dimensions remains to be established.

Our results also raise questions concerning the efficient classical simulation of quantum many-body dynamics. Recent approaches exploit the short memory times expected of chaotic quantum systems to represent influence functionals as matrix product states with low temporal entanglement~\cite{Lerose2021,Sonner2021,Foligno23,Vilkoviskiy26}.
Whether the long-lived memory effects of diffusive quantum systems in one and two spatial dimensions limit the efficiency of such approaches remains an open question.

As discussed in the End Matter, our impurity model is readily implemented on digital quantum simulators, requiring neither the preparation of mixed initial states nor measurements of many-body observables. The distance of the impurity spin from thermal equilibrium can be extracted entirely from single-qubit measurements. While resolving the logarithmic suppression of relaxation may be challenging over experimentally accessible timescales, a clearer signature of diffusion-limited dephasing may be obtained using two nearby impurity spins.%
}

\begin{acknowledgments} 
    \textbf{\textit{Acknowledgements}}.--- We would like to thank Ehud Altman, Ignacio Cirac, David Huse, Shayan Majidy, Benjamin Sorkin, and Zack Weinstein for helpful comments and \href{https://quantumai.google/static/site-assets/downloads/willow-spec-sheet.pdf}{qubit $(6,0)$} of Google's Willow chip for inspiring the auxiliary coherence construction. We would like to thank OpenAI's GPT-6.2 for the improved bound on the elementary Jensen result and Anthropic's Claude Opus and Fable for checking calculations.
    J.A.J. was supported by the National Science Foundation Graduate Research Fellowship Program under Grant No. DGE-2444107. %
    E.M. acknowledges support from the European Union (ERC, STAQQ, 101171399). 

    Views and opinions expressed are however those of the authors only and do not necessarily reflect those of the European Union or the European Research Council Executive Agency. Neither the European Union nor the granting authority can be held responsible for them.

\end{acknowledgments}

%

\clearpage
\appendix
\begin{center}
    {\large\textbf{End Matter}}
\end{center}

\textbf{\textit{Mapping the circuit average to the SSEP.}}---The Hilbert space of two qubits decomposes into three charge sectors, with projectors
\begin{align}
    \Pi_+ = \pi_x^+\pi_y^+,\quad 
    \Pi_0 = \pi_x^+\pi_y^-+\pi_x^-\pi_y^+,\quad
    \Pi_- = \pi_x^-\pi_y^-,
    \nonumber
\end{align}
and corresponding dimensions $d_+=d_-=1$ and $d_0=2$.
Averaging over the Haar measure on charge-conserving unitaries gives
\begin{equation}
    \mathcal M_{xy}(O) \equiv \mathbb{E}_U U O U^\dagger
    =\sum_{q=+,0,-}\frac{\Tr(\Pi_q O)}{d_q}\Pi_q.
\end{equation}
Thus, the Haar average annihilates off-diagonal matrix units in the occupation basis. On diagonal operators, its action is equivalent to exchanging the occupations of sites $x$ and $y$ with probability $1/2$, i.e., $\mathcal M_{xy}=\frac{1}{2}(1+S_{xy})$, where $S_{xy}$ exchanges the occupations of the two sites.

Since the bulk gates are applied independently at Poisson rate $2$ on each bond, the generator of the averaged population dynamics is
\begin{equation}
    \mathcal L_{\rm SSEP}
    =2\sum_{\langle xy\rangle}(\mathcal M_{xy}-1)
    =\sum_{\langle xy\rangle}(S_{xy}-1).
\end{equation}
This is precisely the generator of the continuous-time SSEP with unit exchange rate.

To compute the probability of the measurement history
$\boldsymbol{\sigma}_\uparrow$, we additionally apply the projective measurement map
$O\mapsto\pi_o^+ O\pi_o^+$ at each firing of the system-bath coupling's Poisson clock. On diagonal operators, this map simply removes configurations in which the origin is occupied by a down spin. Averaging over the system-bath coupling's Poisson clock therefore gives the substochastic generator
\begin{equation}
    \mathcal L=\mathcal L_{\rm SSEP}-\lambda\hat\eta_o,
    \label{eq:killed_ssep_generator}
\end{equation}
where $\hat\eta_o$ is the occupation number operator at the origin, with down spins identified as particles.

Writing $\ket{p_0}$ for the initial probability distribution of occupations and $\bra{\mathbf 1}$ for the vector with all entries equal to unity, we obtain
\begin{equation}
    \mathbb E_{\mathcal C}
    [P_{\mathcal C}(\boldsymbol{\sigma}_\uparrow)]
    =\bra{\mathbf 1}e^{t\mathcal L}\ket{p_0}
    =\mathcal P(t).
\end{equation}
This is the survival probability of a stationary target that is destroyed at rate $\lambda$ whenever its site is occupied.

\textbf{\textit{Variational lower bound on target survival.}}---We derive a lower bound on $\mathcal P(t)$ that improves upon the direct application of Jensen's inequality in Eq.~\eqref{eq:stirring_bound}. We initially work on a finite periodic lattice, taking the thermodynamic limit before the long-time limit.

For all the initial product states considered in the main text, the initial probability distribution of the SSEP is uniform over occupation configurations, $p_0(\boldsymbol{\eta})=2^{-|\Lambda|}$, where $\boldsymbol{\eta}=(\eta_x)_{x\in\Lambda}$ with $\eta_x\in\{0,1\}$ denotes a configuration of empty and occupied sites. Consequently, the initial probability vector $\ket{p_0}$ and the final summation vector $\bra{\mathbf{1}}$ are proportional to the same normalized state,
\begin{equation}
    \ket{\Omega}=
    \bigotimes_{x\in\Lambda}
    \frac{\ket{0}_x+\ket{1}_x}{\sqrt{2}},
\end{equation}
where $\ket{0}_x$ and $\ket{1}_x$ denote an empty and occupied site, respectively. Using $H=-\mathcal L$ (which is Hermitian since $\mathcal L$ is real and symmetric), we can therefore express the survival probability as
\begin{equation}
    \mathcal P(t)=\bra{\Omega}e^{-tH}\ket{\Omega}.
    \label{eq:survival_matrix_element}
\end{equation}

Consider an arbitrary normalized trial state $\ket{f}$ with nonnegative amplitudes $f(\eta)\geq 0$ in the occupation basis, and define
\begin{equation}
    M_f=\max_{\boldsymbol{\eta}}
    \frac{\bra{\boldsymbol{\eta}}\ket{f}}
    {\bra{\boldsymbol{\eta}}\ket{\Omega}}.
\end{equation}
By construction, $0\leq M_f^{-1}\bra{\boldsymbol{\eta}}\ket{f}
\leq\bra{\boldsymbol{\eta}}\ket{\Omega}$ for every occupation configuration $\boldsymbol{\eta}$. Furthermore, all matrix elements of $e^{-tH}$ in the occupation basis are nonnegative (since $-H$ is a generator of substochastic dynamics). Hence,
\begin{align}
    \mathcal P(t)
    &=\sum_{\boldsymbol{\eta},\boldsymbol{\eta}'}
    \bra{\Omega}\ket{\boldsymbol{\eta}}
    \bra{\boldsymbol{\eta}}e^{-tH}\ket{\boldsymbol{\eta}'}
    \bra{\boldsymbol{\eta}'}\ket{\Omega}
    \nonumber\\
    &\geq M_f^{-2}
    \sum_{\boldsymbol{\eta},\boldsymbol{\eta}'}
    \bra{f}\ket{\boldsymbol{\eta}}
    \bra{\boldsymbol{\eta}}e^{-tH}\ket{\boldsymbol{\eta}'}
    \bra{\boldsymbol{\eta}'}\ket{f}
    \nonumber\\
    &=M_f^{-2}\bra{f}e^{-tH}\ket{f}\geq M_f^{-2}e^{-t\bra{f}H\ket{f}},
\end{align}
where the final inequality follows from Jensen's inequality, using the expectation $\mathbb E_f[\cdot]=\bra{f}(\cdot)\ket{f}$.
Taking logarithms, we obtain the variational bound
\begin{equation}
    -\log\mathcal P(t)
    \leq 2\log M_f+t\bra{f}H\ket{f}.
    \label{eq:survival_variational_inequality}
\end{equation}
The first term represents the cost of departing from the equilibrium distribution, while the second term bounds the dynamical cost of maintaining the trial state.

We consider product trial states of the form
\begin{equation}
    \ket{f}=\bigotimes_{x\in\Lambda}
    \left[
    \cos\left(\frac{\pi}{4}-\phi_x\right)\ket{0}_x
    +\sin\left(\frac{\pi}{4}-\phi_x\right)\ket{1}_x
    \right],
    \label{eq:product_trial_state}
\end{equation}
with $0\leq\phi_x\leq\pi/4$. The equilibrium state corresponds to $\phi_x=0$ everywhere, while $\phi_x=\pi/4$ corresponds to a locally empty site. For these trial states, the two contributions to Eq.~\eqref{eq:survival_variational_inequality} are
\begin{align}
    2\log M_f
    &=\sum_x\log(1+\sin 2\phi_x),\\
    \bra{f}H\ket{f}
    &=\sum_{\langle xy\rangle}
    \sin^2(\phi_x-\phi_y)
    +\frac{\lambda}{2}(1-\sin 2\phi_o).
\end{align}
To eliminate the contribution from the local killing term, we choose trial profiles satisfying $\phi_o=\pi/4$. Using the inequalities $\log(1+\sin 2\phi_x)\leq 2\phi_x$ and $\sin^2(\phi_x-\phi_y)\leq(\phi_x-\phi_y)^2$, we obtain
\begin{equation}
    -\log\mathcal P(t)
    \leq 2\sum_x\phi_x
    +t\sum_{\langle xy\rangle}(\phi_x-\phi_y)^2.
    \label{eq:survival_variational_functional}
\end{equation}
This inequality holds for any profile satisfying $0\leq\phi_x\leq\pi/4$ and $\phi_o=\pi/4$.

To obtain a continuum bound, we define the lattice profile by averaging a continuum field $\phi(\mathbf r)$ over each unit cell, $\phi_x=\int_{Q_x}d^2r\,\phi(\mathbf r)$, where $Q_x$ is the unit cell centered on $x$. Necessarily, $\sum_x\phi_x=\int d^2r\,\phi(\mathbf r)$. Furthermore, using Jensen's inequality,
\begin{align}
    (\phi_{x+\mathbf e_i}-\phi_x)^2
    &=\left[\int_{Q_x}d^2r\int_0^1du\,
    \partial_i\phi(\mathbf r+u\mathbf e_i)\right]^2
    \nonumber\\
    &\leq\int_{Q_x}d^2r\int_0^1du\,
    |\partial_i\phi(\mathbf r+u\mathbf e_i)|^2,
\end{align}
where $\mathbf e_i$ is a unit lattice vector. Summing over lattice sites and directions gives $\sum_{\langle xy\rangle}(\phi_x-\phi_y)^2\leq\int d^2r\,|\nabla\phi(\mathbf r)|^2$. Thus, Eq.~\eqref{eq:survival_variational_functional} implies the continuum bound
\begin{equation}
    -\log\mathcal P(t)
    \leq\int d^2r\,\left[2\phi+t|\nabla\phi|^2\right].
    \label{eq:continuum_variational_functional}
\end{equation}

Since $\phi_o$ is the average of the continuum field over the unit cell containing the origin, and $0\leq\phi\leq\pi/4$, the condition $\phi_{o}=\pi/4$ requires $\phi=\pi/4$ throughout this cell. For convenience, we impose $\phi=\pi/4$ within a disk of microscopic radius $a$ containing this cell. In two dimensions, the leading large deviation cost is insensitive to the precise size and shape of this region.

Minimizing the functional in Eq.~\eqref{eq:continuum_variational_functional} gives $t\Delta\phi=1$ wherever $\phi>0$ outside the regularized killing region. For a disk of radius $a$, the solution is radially symmetric and has compact support, with $\phi(R)=\phi'(R)=0$ at the outer boundary of the depleted region. Solving the radial equation gives
\begin{equation}
    \phi(r)=\frac{R^2}{2t}
    \left[\log\frac{R}{r}-\frac{1}{2}
    +\frac{r^2}{2R^2}\right],
    \label{eq:optimal_trial_profile}
\end{equation}
for $a\leq r\leq R$, where the boundary condition $\phi(a)=\pi/4$ determines $R$ through
\begin{equation}
    R^2\log\frac{R}{a}-\frac{R^2-a^2}{2}
    =\frac{\pi t}{2}.
\end{equation}
Consequently, $R^2\sim\pi t/\log t$ as $t\to\infty$.

Evaluating the variational functional, we find that the cost of departing from equilibrium is subleading, of order $t/(\log t)^2$, while the dynamical contribution gives
\begin{equation}
    t\int d^2x\,|\nabla\phi|^2
    \sim\frac{\pi^3}{4}\frac{t}{\log t}.
\end{equation}
We therefore obtain $\log\mathcal P(t)\geq-(\pi^3/4+o(1))t/\log t$ as required. Since our trial state has strictly zero occupation at the origin, the bound is independent of the killing rate $\lambda$ and applies also in the limit $\lambda\to\infty$.

\textbf{\textit{Experimental protocol.}}---The squared coherence, $|C(t)|^2$, can be measured using only single-qubit Pauli measurements. For a given circuit realization, choose either $X_a$ or $Y_a$ with equal probability and perform two identical runs of the experiment, measuring the chosen Pauli operator on the impurity spin at the end of each run. For a given choice of Pauli operator, the two measurement outcomes, $m_1,m_2\in\{-1,1\}$, are independent samples from the same Born distribution. Averaging over both the choice of Pauli operator and the measurement outcomes gives
\begin{equation}
    2\,\mathbb E[m_1m_2]
    =\langle X_a(t)\rangle^2+\langle Y_a(t)\rangle^2
    =|C(t)|^2.
    \label{eq:measurement_protocol}
\end{equation}
To measure $\overline{|C(t)|^2}$, a new realization of both the bath dynamics and the system-bath coupling is sampled for each pair of measurements. Alternatively, one can fix a realization of the bath dynamics and average only over the system-bath coupling and measurement outcomes, thereby testing whether diffusion-limited dephasing occurs in typical realizations of the bath dynamics.

Distinguishing subexponential from exponential relaxation over experimentally accessible timescales may be challenging. A clearer signature of diffusion-limited dephasing can be obtained by coupling two impurity spins, $i$ and $j$, to nearby sites of the bath and initializing both in the $\ket{+x}$ state. 
Since both spins can be protected from dephasing by the same charge void, the classical target survival problem has the same leading large deviation cost for two targets at fixed separation as for a single target. We therefore expect their joint coherence to decay much more slowly than the product of their individual coherences.

The joint coherence can be reconstructed by measuring both impurity spins in all four combinations of the $X$ and $Y$ bases:
\begin{align}
    4\langle\sigma_i^+\sigma_j^+\rangle
    =\langle X_iX_j\rangle-\langle Y_iY_j\rangle+i\big(\langle X_iY_j\rangle+\langle Y_iX_j\rangle\big).
\end{align}
This combination isolates the coherence carrying two units of charge, eliminating contributions from charge-neutral operators such as $\sigma_i^+\sigma_j^-$. Diffusion-limited dephasing can then be probed by the ratio
\begin{equation}
    R_{ij}(t)=
    \frac{\langle\sigma_i^+\sigma_j^+\rangle}
    {\langle\sigma_i^+\rangle\langle\sigma_j^+\rangle}.
\end{equation}
We expect $|R_{ij}(t)|$ to become large at late times, reflecting the protection of both coherences by a common charge depleted region.

\clearpage
\onecolumngrid

\begin{center}
\textbf{\large Supplemental Material: Absence of exponential dephasing in two-dimensional diffusive quantum systems}

\vspace{3mm}

J.~Alexander~Jacoby,\textsuperscript{1} Curt von Keyserlingk,\textsuperscript{2} Sarang Gopalakrishnan,\textsuperscript{3} and Ewan McCulloch\textsuperscript{4} 

\vspace{2mm}

\textsuperscript{1}\textit{\small Department of Physics, Princeton University, Princeton, New Jersey 08544, USA}

\textsuperscript{2}\textit{\small Rudolf Peierls Centre for Theoretical Physics, Physics Department, University of Oxford, Parks Road, Oxford OX1 3PU, United Kingdom}

\textsuperscript{3}\textit{\small Department of Electrical and Computer Engineering,
Princeton University, Princeton, NJ 08544, USA}

\textsuperscript{4}\textit{\small Laboratoire de Physique de l'École Normale Supérieure, CNRS, ENS \& Université PSL; 24 rue Lhomond, 75005 Paris, France}

\makeatother

\makeatother

\end{center}

\setcounter{section}{0}
\setcounter{equation}{0}
\setcounter{figure}{0}
\setcounter{page}{1}
\makeatletter
\@addtoreset{equation}{section}  %
\makeatother
\renewcommand{\thesection}{S\arabic{section}}
\renewcommand{\theequation}{\thesection.\arabic{equation}}
\renewcommand{\thefigure}{S\arabic{figure}}

The following table of contents summarizes the supplemental material. The first section addresses ancillaries regarding the tight bounds presented in the main text. They are largely written for the specialist reader. The following sections then provide a detailed and self-contained review of calculations which are referenced in the main text. A number of these calculations are standard but are presented here in very elementary form for completeness (in particular with the non-specialist reader in mind).

\SMtableofcontents

\section{Tight bound ancillaries}

\subsection{Upper bound on target survival}
In the End Matter, we proved a variational lower bound on the target survival probability, $\mc{P}\l T\r$, of a stationary target in the symmetric exclusion process. We show that the occupation-time large deviation principle established in Refs.~\cite{Chang_04,Landim_2017} implies an asymptotic upper bound on $\mathcal P(T)$ that matches the variational lower bound derived in the End Matter.

Let
\begin{equation}
    A_T=\frac{1}{T}\int_0^T dt\,\eta_o(t)
\end{equation}
denote the fraction of time for which the origin is occupied by a particle. For the two-dimensional SSEP initialized in its equilibrium distribution at half filling, the occupation-time large deviation principle of Ref.~\cite{Landim_2017} implies that, for any $0<\epsilon<1/2$,
\begin{equation}
    \limsup_{T\to\infty}
    \frac{\log T}{T}\log\Pr(A_T\leq\epsilon)
    \leq-I(\epsilon),
    \label{eq:occupation_ldp}
\end{equation}
where $I(\beta)=\pi[\arcsin(2\beta-1)]^2$. Note that our rate function differs by a factor of two from that in Ref.~\cite{Landim_2017}, since the particle exchange rate in our convention is unity, rather than $1/2$.

For a given trajectory of the SSEP, the probability that the target survives is $\exp(-\lambda T A_T)$. Averaging over the SSEP trajectories therefore gives
\begin{equation}
    \mathcal P(T)=\mathbb E_{\rm SSEP}
    \left[e^{-\lambda T A_T}\right].
\end{equation}

For any fixed $\epsilon>0$, we can bound this expectation by separating trajectories according to whether $A_T\leq\epsilon$ or $A_T>\epsilon$, giving $\mathcal P(T) \leq\Pr(A_T\leq\epsilon)+e^{-\lambda T\epsilon}$.
Taking $T\to\infty$ at fixed $\epsilon>0$, the second term is negligible on the large deviation scale $T/\log T$. Using Eq.~\eqref{eq:occupation_ldp}, we therefore obtain
\begin{equation}
    \limsup_{T\to\infty}
    \frac{\log T}{T}\log\mathcal P(T)
    \leq-I(\epsilon).
\end{equation}
Since this inequality holds for every fixed $0<\epsilon<1/2$, we can subsequently take $\epsilon\to0$, yielding
\begin{equation}
    \limsup_{T\to\infty}
    \frac{\log T}{T}\log\mathcal P(T)
    \leq-I(0)=-\frac{\pi^3}{4},
\end{equation}
for any fixed absorption rate $\lambda>0$.

\subsection{Lower bound on target survival with depolarization}
We now generalize the variational lower bound derived in the End Matter to the depolarized case. Local depolarization at rate $\gamma$ resets the occupation of each site independently to 0 or 1 with equal probability. The mapping to target survival therefore proceeds as before, but with the modified Hamiltonian
\begin{equation}
    H_\gamma=H+\gamma\sum_x(1-\ket{+}_x\bra{+}_x),
\end{equation}
where $\ket{+}_x=(\ket{0}_x+\ket{1}_x)/\sqrt{2}$.
For the product trial states in Eq.~\eqref{eq:product_trial_state}, depolarization contributes an additional term $\gamma\sum_x\sin^2\phi_x$ to the energy. Using $\sin^2\phi_x\leq\phi_x^2$ and Jensen's inequality, $\sum_x\phi_x^2\leq\int d^2r\,\phi(\mathbf r)^2$, we obtain the continuum bound
\begin{equation}
    -\log\mathcal P_\gamma(t)
    \leq\int d^2x\,\left[2\phi+
    t|\nabla\phi|^2+\gamma t\phi^2\right].
\end{equation}
Taking $t\to\infty$ at fixed $\gamma>0$, the first term (associated with the cost of deviating from the initial state) does not contribute to the asymptotic decay rate. Minimizing the remaining functional gives $(\Delta-\gamma)\phi=0$ outside the microscopic killing region. The solution satisfying $\phi(a)=\pi/4$ and $\phi(\infty)=0$ is
\begin{equation}
    \phi(r)=\frac{\pi}{4}
    \frac{K_0(\sqrt{\gamma}r)}{K_0(\sqrt{\gamma}a)},
\end{equation}
where $K_0$ is the modified Bessel function of the second kind. Evaluating the functional using this profile gives, as $\gamma\to0$,
\begin{equation}
    \int d^2x\,\left[|\nabla\phi|^2+\gamma\phi^2\right]
    \sim\frac{\pi^3}{4\log(1/\gamma)}.
\end{equation}
Consequently,
\begin{equation}
    \limsup_{t\to\infty}
    -\frac{1}{t}\log\overline{|C(t)|^2}
    \leq\frac{\pi^3/2+o(1)}{\log(1/\gamma)}.
\end{equation}

\section{Setup and statistical mechanics model}\label{sect:setup}
\subsection{Setup}
In this section, we will briefly review the setup and fill in some missing details of the circuit average. We will work in the ``dual'' $\mbf{1}$ and $\pZ$ basis rather than the population basis. The full circuit averaged expression for the average square coherence can identically be rewritten
\begin{gather}\label{eq:top_circuit_avg}
    \overline{\lv C\l T \r \rv^{2}} = 4 \expect{\mc{C}, \mbf{J}}\lb\lv \tr{\sigma^{-}_{a}\l T \r \ket{+x_{a}}\bra{+x_{a}}\otimes \rho_{\Lambda}} \rv^{2}\rb = \expect{\Phi_{ao},\Phi_{\Lambda}} \  \expect{U\vert \Phi_{\Lambda}} \ \expect{\mbf{J}}\lv \tr{U^{\dagger}\l T\r \sigma^{-}_{a}U\l T \r \sigma^{+}_{a} \otimes \rho_{\Lambda}}\rv^{2}, \\
    {\rm where } \qquad \expect{U\vert \Phi_{\Lambda}}\lb f\l U_{b}\l\tau \r, \bar{U}_{b}\l\tau \r \r\rb = \int \prod_{\l b,\tau\r \in \Phi_{\Lambda}} d\mu\l U_{b}\l\tau \r\r\,  f\l U_{b}\l\tau \r, \bar{U}_{b}\l\tau \r \r \,. \nonumber
\end{gather}
Here $U(T)$ indicates the unitary evolution of both the system and the bath and the density matrix $\rho_{\Lambda}$ is the initial state on the bath. As noted in the main text, the diagonal matrix elements are the only consequential feature, as they do not mix with the off-diagonal ones in the bound. As an aid to the reader, we compile a table of the notation employed in \autoref{tab:averages}. 
\begin{table}[h!]
    \caption{Notation for the averages. They are taken in the order listed: over the Ising couplings and then the unitary gates at fixed spacetime applications of Haar and Ising unitaries, then over the spacetime applications (Poisson processes).}
    \label{tab:averages}%
    \renewcommand{\arraystretch}{2.0}
    \setlength{\tabcolsep}{10pt}
    \begin{tabular}{l@{\qquad}p{0.68\textwidth}}
    \hline\hline
    Symbol & Meaning \\
    \hline
    $\Phi_{\Lambda}$ & Haar gate bonds and times $\l b, \tau \r$: Poisson point process of rate $2$ on each bond $b \in B\l \Lambda \r$, with $\tau \in \l 0 , T \rb$. \\
    $\Phi_{ao}$ & Times of Ising interactions: a Poisson process of rate $\lambda$ on $\l 0 , T \rb$. \\
    $U_{b}\l \tau \r$ & Haar random, $U(1)$-conserving two-spin gate which acts on spins in the bond $b$ at time $\tau$, with $\l b, \tau \r \in \Phi_{\Lambda}$. \\
    $\mbf J = \lcb J_{\tau} \rcb$ & Ising couplings, one for each $\tau \in \Phi_{ao}$, independent and uniform on $\lb 0 , 2\pi \r$. \\
    \hline
    $\expect{\mbf J}\lb \,\cdot\, \rb$ & Average over the Ising couplings, at fixed gates, $\Phi_{\Lambda}$, and $\Phi_{ao}$. \\
    $\mc{M}_{b}\lb \,\cdot\, \rb$ & Haar average of a single gate, $\int d\mu\l U_{b} \r \, U^{\dagger}_{b} \l \,\cdot\, \r U_{b}$, with $\mu$ the Haar measure on $U(1)$-conserving two-site gates. \\
    $\expect{U\vert \Phi_{\Lambda}}\lb \, \cdot\, \rb$ & Haar average over all gates at fixed $\Phi_{\Lambda}$ as defined in \autoref{eq:top_circuit_avg}. \\
    $\expect{\Phi_{\Lambda},\Phi_{ao}}\lb \,\cdot\, \rb$ & Average over the spacetime application of Haar gates and of the time of Ising interactions. Apply Haar gates to each bond $b\in B\l \Lambda\r$ at a rate $2$. Apply an Ising interaction to $ao$ at a rate $\lambda$. \\
    $\overline{\l \,\cdot\, \r}$ & Couplings, gates, and spacetime locations of gates (\textit{i.e.}, all averages). \\
    \hline\hline
    \end{tabular}
\end{table}
Again, we consider the evolution under fixed unitary gates and the reduced density matrix on $a$ at time $T$ becomes 
\begin{equation}\label{eq:evolved_aux_density_mat}
    \rho_{a}\l T\r = \frac{1}{2}\sum_{\mbs{\sigma},\bar{\mbs{\sigma}}} \tr{A_{\mbs{\sigma}}\rho_{\Lambda}A_{\bar{\mbs{\sigma}}}^{\dagger}}
    \begin{pmatrix}
        e^{\frac{i}{2}\sum_{\tau\in \Phi_{ao}} J_{\tau} \l \sigma_{\tau} - \bar{\sigma}_{\tau}\r} & e^{\frac{i}{2}\sum_{\tau\in \Phi_{ao}} J_{\tau} \l\sigma_{\tau} + \bar{\sigma}_{\tau}\r}  \\
        e^{\frac{-i}{2}\sum_{\tau\in \Phi_{ao}} J_{\tau} \l\sigma_{\tau} + \bar{\sigma}_{\tau}\r} & e^{\frac{-i}{2}\sum_{\tau\in \Phi_{ao}} J_{\tau} \l\sigma_{\tau} - \bar{\sigma}_{\tau}\r}
    \end{pmatrix}
    \qquad A_{\boldsymbol{\sigma} }\equiv \mathcal{T}\lb \prod_{\l b, \tau\r \in \Phi_{\Lambda}} U_{b}\l \tau\r \prod_{\tau' \in \Phi_{ao}} \pi^{\sigma_{\tau'}}_{o}\rb
\end{equation}
where $\mc{T}$ is the time ordering symbol. Then, we define the Keldysh amplitude $\mc{A}_{\mbs{\sigma}, \bar{\mbs{\sigma}}} \equiv \tr{A_{\mbs{\sigma}}\rho_{\Lambda}A_{\bar{\mbs{\sigma}}}^{\dagger}}$ and the coherence at fixed system-bath couplings is $C_{\mbf{J}}\l T\r \equiv  \sum_{\mbs{\sigma}, \bar{\mbs{\sigma}}} \mc{A}_{\mbs{\sigma}, \bar{\mbs{\sigma}}}\exp \l {i \sum_{\tau\in \Phi_{ao}}J_{\tau}\l\frac{\sigma_{\tau} + \bar{\sigma}_{\tau}}{2}\r}\r$.

\subsection{Dephasing and circuit average inequalities}
The non-negative, real probability of a measurement record $\mbs{\sigma}$ is $P\l \mbs\sigma\r \equiv\mc{A}_{\mbs{\sigma}, \mbs{\sigma}}$, from which we define the diagonal correlator $C^{D}_{\mbf J}\l T \r \equiv \sum_{\mbs\sigma}P\l \mbs\sigma\r e^{i\sum_{\tau}J_{\tau}\sigma_{\tau} }$. Now let us average the product of the correlator (and diagonal correlator) with the conjugate diagonal correlator over each $J_{\tau}$ drawn uniformly from the interval $ \lb 0 , 2\pi \r$
\begin{subequations}\label{eq:Keldysh_covariances}
\begin{eqnarray}
    \expect{\mbf J}\lb C_{\mbf J}\l T \r \bar{C}^{D}_{\mbf J}\l T\r \rb &=& \sum_{\mbs{\sigma}, \bar{\mbs{\sigma}}, \mbs{\eta}} P\l \mbs \eta\r \mc{A}_{\mbs{\sigma},\bar{\mbs{\sigma}}}\prod_{\tau \in \Phi_{ao}}\int_{0}^{2\pi}\frac{dJ_{\tau}}{2\pi}e^{i\l \frac{\sigma_{\tau} + \bar{\sigma}_{\tau}}{2} - \eta_{\tau}\r J_{\tau}} 
    = \sum_{\mbs \sigma}\l P\l\mbs \sigma\r\r^{2} \label{eq:C_Cdag_cov} \\
    \expect{\mbf J}\lb C^{D}_{\mbf J}\l T\r \bar{C}^{D}_{\mbf J}\l T\r \rb &=& \sum_{\mbs\sigma \mbs\eta} P\l \mbs\sigma\r P\l \mbs \eta\r \prod_{\tau \in \Phi_{ao}}\int_{0}^{2\pi}\frac{dJ_{\tau}}{2\pi}e^{i\l \sigma_{\tau}  - \eta_{\tau}\r J_{\tau}} 
    = \sum_{\mbs \sigma}\l P\l \mbs\sigma\r\r^{2} \label{eq:Cdag_Cdag_cov}
\end{eqnarray}
\end{subequations}
where $\bar{\cdot}$ represents complex conjugation. Note that the first line is self-conjugate and therefore that $\expect{\mbf J}\lb \bar{C}_{\mbf J}\l T \r {C}^{D}_{\mbf J}\l T\r \rb = \sum_{\mbs \sigma}\l P\l \mbs \sigma\r\r^{2}$ also. To derive equation \autoref{eq:Keldysh_covariances}, we made use of the following identities
    \begin{gather}\label{eq:dephasing_kroneckers}
        \frac{\sigma_{\tau} + \bar{\sigma}_{\tau}}{2} - \eta_{\tau} = \begin{cases}
            \pm 1 & \sigma_{\tau}\neq \bar{\sigma}_{\tau} \\
            \pm 2 & \sigma_{\tau} = \bar{\sigma}_{\tau}\neq\eta_{\tau} \\
            0 & \sigma_{\tau} = \bar{\sigma}_{\tau} = \eta_{\tau}
        \end{cases}
         \qquad \rm{and} \qquad
        \sigma_{\tau} - \eta_{\tau} = 
        \begin{cases}
            \pm 2 & \sigma_{\tau} \neq \eta_{\tau} \\
            0 & \sigma_{\tau} = \eta_{\tau}
        \end{cases}
    \end{gather}
in addition to the fact that $\int\frac{d\theta}{2\pi}e^{in\theta} = \delta_{n,0} \ \ \forall \, n \in \mathbb{Z}$. Since a norm squared is always positive we know that $\lv C_{\mbf J}\l T \r - C^{D}_{\mbf J}\l T \r\rv^{2}\geq 0 $, and therefore
\begin{equation}\label{eq:dephasing_bound}
    0\leq \expect{\mbf J}\lb \lv C_{ \mbf J}\l T \r - C^{D}_{\mbf J}\l T \r\rv^{2}\rb  = \expect{\mbf J}\lb\lv C_{\mbf J}\l T \r\rv^{2} \rb  - \sum_{\mbs \sigma}\l P\l \mbs \sigma\r\r^{2} \qquad \implies\qquad \expect{\mbf J}\lb\lv C_{\mbf J}\l T \r\rv^{2} \rb \geq \sum_{\mbs \sigma}\l P\l\mbs \sigma\r\r^{2}.
\end{equation}
The above inequality holds for all choices of unitary and is solely a feature of the averaged Ising interaction, which can be viewed, equivalently, as a controlled phase gate.

Another inequality is necessary. The probability of a trajectory $\mbs \sigma$ is real (furthermore non-negative and $\sum_{\mbs \sigma} \l P\l \mbs \sigma \r\r^{2} \leq 1$). Therefore, we can apply a second Jensen inequality over the gate Haar averages:
\begin{equation}
    \overline{\lv C \l T \r\rv^{2}}\geq \expect{\Phi_{ao},\Phi_{\Lambda}} \  \expect{U\vert \Phi_{\Lambda}}\lb\sum_{\mbs \sigma} \l P\l \mbs \sigma \r\r^{2}\rb = \expect{\Phi_{ao},\Phi_{\Lambda}} \  \sum_{\mbs \sigma} \expect{U\vert \Phi_{\Lambda}}\lb \l P\l \mbs \sigma \r\r^{2}\rb \geq \expect{\Phi_{ao},\Phi_{\Lambda}} \  \sum_{\mbs \sigma} \l \expect{U\vert \Phi_{\Lambda}}\lb  P\l \mbs \sigma \r\rb \r^{2}.
\end{equation}
The above sum is nontrivial to compute, but is lower bounded (and in fact dominated by) two of its terms: the all up $\mbs{\sigma}_{\uparrow} \equiv \lcb \sigma_{\tau} = +1 \ \  \forall\,  \tau \in \Phi_{ao}\rcb$  and all down $\mbs{\sigma}_{\downarrow} \equiv \lcb \sigma_{\tau} = -1 \ \  \forall\,  \tau \in \Phi_{ao}\rcb$ measurement records. We will consider only $\mbs{\sigma}_{\uparrow}$, and bound as 
\begin{equation}\label{eq:single_record_ineq}
    \overline{\lv C \l T \r\rv^{2}} \geq \expect{\Phi_{ao},\Phi_{\Lambda}} \  \sum_{\mbs \sigma} \l \expect{U\vert \Phi_{\Lambda}}\lb  P\l \mbs \sigma \r\rb \r^{2} \geq \expect{\Phi_{ao},\Phi_{\Lambda}} \  \l \expect{U\vert \Phi_{\Lambda}}\lb  P\l \mbs \sigma_{\uparrow} \r\rb \r^{2} \geq   \l  \expect{\Phi_{ao},\Phi_{\Lambda}} \ \expect{U\vert \Phi_{\Lambda}}\lb  P\l\mbs \sigma_{\uparrow} \r\rb \r^{2}
\end{equation}
where in the last step we used a Jensen inequality on the spacetime locations of gates (this order of inequalities is notationally simpler but we could also have grouped it with the Haar average Jensen inequality). While dropping all but one term may appear counterintuitive, we lose at most a square because $ \sum_{\mbs \sigma} \l P\l \mbs \sigma \r\r^{2}= e^{-S_{\l 2 \r}\l P\l \mbs \sigma\r \r}$ and $S_{\l\infty\r}\leq S_{\l 2 \r} \leq 2 S_{\l \infty\r }$, where $S_{\l \alpha\r}$ is the R\'enyi-$\alpha$ entropy.

\subsection{Statistical mechanics model and continuous time limit}
We can now explicitly evaluate $ \expect{\Phi_{ao},\Phi_{\Lambda}} \ \expect{U\vert \Phi_{\Lambda}}\lb  P\l \mbs \sigma_{\uparrow} \r\rb $ to gain an explicit form for the right hand side of \autoref{eq:single_record_ineq}. It is helpful to rewrite $P$ in a folded superoperator notation in which the trace is written 
\begin{equation}
    \tr{A^{\dagger} B\  \rho } = \mel{\mbf{1}_{\Lambda}}{ \,  B\otimes \bar{A}\, }{\rho}
\end{equation}
where we use the mapping $\ket{O} = \sum_{ij} O_{ij}\ket{i\bar{j}}$ and $\bar{A}$ denotes the complex conjugate (we will henceforth drop the tensor product). For the initial conditions considered in the main text we may take $\ket{\rho} = \ket{\mbf{1}_{\Lambda}}/\braket{\mbf{1}_{\Lambda}}$. Recalling that each individual gate is independent, we evaluate $\expect{U_{b}\l\tau\r} U_{b}\l\tau\r\bar{U}_{b}\l\tau\r$: 
\begin{equation}
    \expect{U_{b}\l \tau \r}\lb U_{b}\l\tau \r  \bar{U}_{b}\l \tau \r \rb = \sum_{n = -2,0,+2}\frac{\ket{Q^{n}_{b}}\bra{Q^{n}_{b}}}{\braket{Q^{n}_{b}}} = \sum_{n = -2,0,+2}d_{n}^{-1}\ket{Q^{n}_{b}}\bra{Q^{n}_{b}} \equiv \mc{M}_{b}\l \tau \r
\end{equation}
where, with $b =\l  \mbf{x},\mbf{y}\r$, $Q^{+2}_{b} =  \pi^{+1}_{\mbf{x}}\pi^{+1}_{\mbf{y}}$, $Q^{-2}_{b} = \pi^{-1}_{\mbf{x}}\pi^{-1}_{\mbf{y}}$, and $Q^{0}_{b}  = \pi^{+1}_{\mbf{x}}\pi^{-1}_{\mbf{y}}+\pi^{-1}_{\mbf{x}}\pi^{+1}_{\mbf{y}}$ with $d_{n} = \tr{Q^{n}_{b}}$ (where the trace is taken only over sites in $b$). In the Weingarten calculus, there is only an identity contraction and each block defined by the $\mc{Q}^{n}$ is Haar-random, so we simply project onto the identity on each of these three blocks. The block structure prevents this average from becoming trivial: instead it yields the Symmetric Exclusion Process (SSEP). The projectors that enforce the measurement record can also straightforwardly be put into the folded representation: we define $\Pi^{\mbs \sigma_{\uparrow} }_{o}\l\tau\r \equiv \pi^{+1}_{o}\l \tau \r\bar{\pi}^{+1}_{o}\l \tau \r$. The probability of the all-up record can be written 
\begin{equation}
    \expect{U\vert \Phi_{\Lambda}}\lb  P\l \mbs \sigma_{\uparrow} \r\rb  = \frac{1}{\braket{\mbf{1}_{\Lambda}}}\mel{\mbf{1}_{\Lambda}}{\mc{T}\prod_{\substack{\l b, \tau \r \in \Phi_{\Lambda} \\ \tau' \in \Phi_{ao}}} \mc{M}_{b}\l \tau\r \Pi^{\mbs \sigma_{\uparrow}}_{o}\l \tau' \r}{\mbf{1}_{\Lambda}}
\end{equation}
For the sake of simplicity, rather than providing an explicit matrix form for $\Pi$ and $\mc{M}$, we will describe the non-trivial matrix elements in the operator state mapping in \autoref{tab:transition_rules}.
\begin{table}[h!]
\begin{mdframed}[roundcorner=10pt, backgroundcolor=gray!15, userdefinedwidth=0.6\textwidth, align=center]%
\large

\centering
\renewcommand{\arraystretch}{1.6}
\begin{tabular}{@{} c c c @{}}
    \hline
    \textbf{Initial State} & & \textbf{Transition} \\
    \hline
    $\ket{\mbf{1}_{\mbf{x}}\mbf{1}_{\mbf{y}}}$ & $\xrightarrow[]{ \mc{M}_{\mbf{x}, \mbf{y}}}$ & $\ket{\mbf{1}_{\mbf{x}}\mbf{1}_{\mbf{y}}}$ \\ \hline
    $\ket{\mbf{Z}_{\mbf{x}}\mbf{Z}_{\mbf{y}}}$ & $\xrightarrow[]{ \mc{M}_{\mbf{x}, \mbf{y}}}$ & $\ket{\mbf{Z}_{\mbf{x}}\mbf{Z}_{\mbf{y}}}$ \\ \hline
    $\ket{\mbf{1}_{\mbf{x}}\mbf{Z}_{\mbf{y}}}$ & $\xrightarrow[]{ \mc{M}_{\mbf{x}, \mbf{y}}}$ & $\frac{1}{2}\l \ket{\mbf{1}_{\mbf{x}}\mbf{Z}_{\mbf{y}}}+ \ket{\mbf{Z}_{\mbf{x}}\mbf{1}_{\mbf{y}}}\r$ \\ \hline
    $\ket{\mbf{Z}_{\mbf{x}}\mbf{1}_{\mbf{y}}}$ & $\xrightarrow[]{ \mc{M}_{\mbf{x}, \mbf{y}}}$ & $\frac{1}{2}\l \ket{\mbf{1}_{\mbf{x}}\mbf{Z}_{\mbf{y}}}+ \ket{\mbf{Z}_{\mbf{x}}\mbf{1}_{\mbf{y}}}\r$ \\ \hline
     Off-Diagonal &$\xrightarrow[]{ \mc{M}_{\mbf{x}, \mbf{y}}}$ & $0$ \\ \hline
    $\ket{\mbf{1}_{o}}$ & $\xrightarrow[]{ \Pi^{\mbs \sigma_{\uparrow}}_{o}}$ & $\frac{1}{2}\l \ket{\mbf{1}_{o}}+ \ket{\mbf{Z}_{o}}\r$ \\ \hline
    $\ket{\mbf{Z}_{o}}$ & $\xrightarrow[]{ \Pi^{\mbs \sigma_{\uparrow}}_{o}}$ & $\frac{1}{2}\l \ket{\mbf{1}_{o}}+ \ket{\mbf{Z}_{o}}\r$ \\ \hline
    Off-diagonal & $\xrightarrow[]{ \Pi^{\mbs \sigma_{\uparrow}}_{o}}$ & 0 \\ \hline
\end{tabular}
\caption{List of transition rules in the $\mbf{1}$ and $\pZ$ basis.}
\label{tab:transition_rules}
\end{mdframed}
\end{table}

We now explicitly take the Poisson process averages to achieve a simple expression for $\expect{\Phi_{ao},\Phi_{\Lambda}} \ \expect{U\vert \Phi_{\Lambda}}\lb  P\l \mbs \sigma_{\uparrow} \r\rb  \equiv \mc{P}\l T \r$, which we will refer to as the \textit{survival probability}. Instead of a Poisson process of rate $\lambda$ for $\Pi^{\mbs \sigma_{\uparrow}}_{o}$ and a Poisson process on each bond of rate $2$ for $\mc{M}_{b}$, we consider the joint Poisson process of rate $\lambda + 2 \lv B\l \Lambda\r \rv \equiv R$ with which we apply the operator $\l 2\sum_{b\in B\l\Lambda\r}\mc{M}_{b}+ \lambda \Pi^{\mbs \sigma_{\uparrow}}_{o}\r/R$. Momentarily, we take $\Lambda$ to be finite. This grouping is identically equivalent for independent Poisson processes. Let us call the joint Poisson process $\Phi$: over a time $T$ we get 
\begin{eqnarray}\label{eq:ct_Poisson}
    &&\expect{\Phi}\prod_{\tau\in \Phi}  \l 2\sum_{b\in B\l\Lambda\r}R^{-1}\mc{M}_{b}+ \lambda R^{-1} \Pi^{\mbs \sigma_{\uparrow}}_{o}\r = \sum_{n=0}^{\infty} \frac{\l RT\r^{n}e^{-RT}}{n!}\l 2\sum_{b\in B\l\Lambda\r}R^{-1}\mc{M}_{b}+ \lambda R^{-1} \Pi^{\mbs \sigma_{\uparrow}}_{o}\r^{n} \nonumber \\
    &&= \exp\l \l 2\sum_{b\in B\l\Lambda\r}\mc{M}_{b}+ \lambda  \Pi^{\mbs \sigma_{\uparrow}}_{o}\r T -RT \r = \exp\l\l 2\sum_{b\in B\l\Lambda\r}\l \mc{M}_{b} -1\r+ \lambda  \l \Pi^{\mbs \sigma_{\uparrow}}_{o} -1\r\r T \r.
\end{eqnarray}
Let us define $\mc{L} = 2\sum_{b\in B\l \Lambda\r}\l \mc{M}_{b} -1\r$, the generator of the SSEP, and $\mc{B}_{o} = \l \Pi^{\mbs \sigma_{\uparrow}}_{o} - 1 \r$, a bath of $\mbf{Z}$ operators held at density $1/2$. Then the survival probability is
\begin{equation}\label{eq:emptying_prob}
    \overline{\lv C\l T \r \rv^{2}} \geq \mc{P}\l T \r^{2}, \quad \mc{P}\l T \r = \frac{1}{\braket{\mbf{1}_{\Lambda}}}\mel{\mbf{1}_{\Lambda}}{e^{\l\mc{L} + \lambda \mc{B}_{o} \r T}}{\mbf{1}_{\Lambda}}. 
\end{equation}
This is precisely the probability that a lattice $\Lambda$ which has a bath at density $1/2$ of $\mbf{Z}$ walkers which evolve under the SSEP is empty of $\mbf{Z}$ walkers at a time $T$. In the next section we will return to before the average on $\Phi_{ao}$ and $\Phi_{\Lambda}$ and find a simple way to calculate in a stochastic process representation.

\section{Elementary Jensen inequality bound on survival probability}\label{sect:exact_bounds}

We briefly review the SSEP as a continuous time stochastic model in the so-called ``stirring'' representation \cite{Harris1972,LiggettBook}. Each site in $\Lambda$ carries a label $\eta\l\mbf{x},t\r \in \lcb 0,1 \rcb$ (labels $0$ correspond to $\ket{\mbf{1}}$ and labels $1$ correspond to $\ket{\mbf{Z}}$). Each bond of the lattice $\Lambda$ fires according to an independent Poisson clock, with rate $1$. When a bond $ b= \l \mbf{x}, \mbf{y}\r\in B\l \Lambda \r $ fires it takes $\eta\l \mbf{x}, t \r \to \eta\l \mbf{y}, t\r$ and vice-versa, swapping their labels (stirring dynamics). We can lift the stochastic model to an enlarged space in which $\tilde{\eta}\l\mbf{x},t\r \in \lcb 0,1 \rcb \times \mathbb{R}_{\geq} $, where the bit represents the same operator state label as previously and we call the non-negative number the ``time'' label. 
The initial conditions are $\tilde{\eta}\l\mbf{x},0\r = \l 0 , 0  \r  \, \forall\, \mbf{x} \in \Lambda$. 
We define a binary white noise function $\xi_{D}\l t \r: \Phi_{ao}\to  \lcb 0, 1 \rcb$ independently sampled from the equal probability Bernoulli distribution.

The projector onto the all-up history in this basis acts by randomizing the state $\tilde{\eta}\l o, t \r \to \l \xi_{D}\l t \r, t \r $ at each time $t \in \Phi_{ao}$, i.e. at rate $\lambda$ (all time labels $t>0$ correspond to sampled coins).
A dramatic simplification occurs: all sampled coins (time label $t>0$) have i.i.d. equal probability Bernoulli occupation labels. Swapping their occupation labels with the bath is therefore trivial in terms of the underlying occupation labels. Thus we reject such swaps, only swapping the occupation at $t\in \Phi_{ao}$ when $\tilde{\eta}\l o, t \r = (0,0)$. The bath can only introduce new sampled coins to the system, converting it into a deterministic object.
The sampling of the occupation label can then be deferred until the final time $T$, when we will demand that there be none.

Now, let us define the sampled coin occupation function and the total number of sampled coins as 
\begin{equation}\label{eq:occupations}
    \tilde{n}_{\tau}\lb \l \xi_{D}\l \tau' \r, \tau ' \r \rb = 
    \begin{cases}
        \delta\l \tau - \tau ' \r & \tau' > 0 \\
        0 & \tau' \leq 0 
    \end{cases}
    \qquad {\rm and} \qquad \mc{N}\l t \r = \sum_{\mbf{x}\in \Lambda} \int d\tau\,  \tilde{n}_{\tau} \lb \tilde{\eta}\l \mbf{x},t \r \rb,
\end{equation}
which are random variables drawn from nontrivial distributions. Denoting the averaging over the stirring dynamics $\mathbb{E}_{S}\lb ... \rb$ the probability that the final state is empty of $\pZ$s and therefore survives the trace in \autoref{eq:emptying_prob} is 
\begin{eqnarray}\label{eq:imbalance_FCS}
    \mathcal{P}\l T \r = \expect{\Phi_{ao}, S}\lb e^{-\ln\l 2 \r \mc{N}\l T \r}\rb\geq e^{-\ln\l 2 \r \expect{\Phi_{ao}, S}\lb \mc{N}\l T\r\rb},
\end{eqnarray}
where we have sampled on $\xi_{D}$ to get $2^{-\mc{N}\l T\r}$.
The annealing inequality is Jensen's, using the convexity of $f\l x \r = e^{x}$ (which holds for $x\in \mathbb{R}$). A similar methodology was developed in \cite{Arratia} to prove an equivalent result.

We can now move from the stochastic model to a deterministic reaction diffusion equation description of the averaged density defined as
\begin{equation}\label{eq:deferon_density}
    \tilde{n}\l \mbf{x}, t\r =  \expect{\Phi_{ao}, S}\lb \int d\tau\, \tilde{n}_{\tau} \lb \tilde{\eta}\l \mbf{x},t \r \rb \rb.
\end{equation}
Note, $\mc{N}\l t \r = \sum_{\mbf{x}}\tilde{n}\l\mbf{x},t\r $ with $\mc{N}\l t \r$ the mean value henceforth.

The continuous time limit allows us to evaluate additively in a bath and random walk term. We begin with the bath term. Here, we consider the dynamics of the density at site $o$ over a time window $dt$. Let us define the sampled coin occupation function at $o$, $\tilde{O}\l t \r \equiv \int d\tau\,  \tilde{n}_{\tau} \lb \tilde{\eta}\l o, t \r\rb$, 
noting that $\mathbb{E}_{\Phi_{ao}, S}\lb \tilde{O}\l t \r\rb = \tilde{n}\l o , t \r$.

Then, we see that
\begin{equation}
    \tilde{O}\l t+dt \r = \#\l \lv \Phi_{ao}, \l t, t+dt\rb\rv \r \l 1 -\tilde{O}\l t\r \r + \tilde{O}\l t\r \qquad {\rm where} \qquad 
    \#\l \lv \Phi_{ao}, \l t, t+dt\rb\rv \r = 
    \begin{cases}
        0 &  \lv \Phi_{ao} \cap \l t , t+dt\rb \rv= 0 \\
        1 & \lv \Phi_{ao} \cap \l t , t+dt\rb \rv >  0
    \end{cases}.
\end{equation}
 Now, a trivial rearrangement and expectation value $\mathbb{E}_{\Phi_{ao}, S}$ yields
\begin{equation}
    \tilde{n}\l o , t+ dt \r - \tilde{n}\l o , t  \r = \lambda dt\l 1 - \tilde{n}\l o , t \r\r
\end{equation}
where we use the independence of the interval $\l t, t+dt \rb$ from $t$ to It\^o evaluate. 
The stirring term is straightforward, using the fact that linear expectation values of the density in the SSEP evolve exactly under the heat equation
$\partial_{t} \tilde{n}\l\mbf{x}, t \r = \Delta \tilde{n}\l \mbf{x}, t \r $
where $\Delta$ is the appropriate lattice Laplacian. This is true because under the stirring dynamics a given (time-labeled) sampled coin will always undergo a random walk completely independent of the lattice configuration. Thus we arrive at our reaction diffusion equation per the main text,
\begin{equation}\label{eq:injection_eqm}
    \frac{\partial}{\partial t }\tilde{n}\l \mbf{x}, t \r =\Delta  \tilde{n}\l \mbf{x}, t \r +\lambda \l 1 - \tilde{n}\l \mbf{x},t \r\r \delta_{\mbf{x}, o} .%
\end{equation}

We first Laplace transform Eq.~\ref{eq:injection_eqm}, 
$\l s - \Delta + \lambda \delta_{\mbf{x},o}\r \that{n}\l \mbf{x},s\r = \lambda\delta_{\mbf{x},o}/s$.
We then evaluate $\hat{\mc{N}}\l s \r = \l \lambda/s\r\sum_{\mbf{x}\in \Lambda}\hat{G}\l \mbf{x}, o ,  s \r$ 
The Green's function itself can be evaluated via the Sherman-Morrison theorem \cite{ShermanMorrison} and simplified by the fact that the second argument need only be evaluated at the origin,
\begin{eqnarray}\label{eq:screened_Green's_fn}
    \hat{G}\l\mbf{x},o,s\r &=& \hat{G}_{0}\l \mbf{x},o,s \r - \lambda \frac{\hat{G}_{0}\l \mbf{x},o,s \r \hat{G}_{0}\l o,o,s \r}{1+ \lambda \hat{G}_{0}\l o,o ,s \r} = \frac{\hat{G}_{0}\l \mbf{x},o,s \r }{1+ \lambda \hat{G}_{0}\l o,o ,s \r}
\end{eqnarray}
with $\hat{G}_{0}$ the free Green's function. We therefore find that the Laplace transform of the occupation is
\begin{equation}
    \hat{\mc{N}}\l s \r = \frac{\lambda }{s}\frac{\sum_{\mbf{x}\in \Lambda}\hat{G}_{0}\l \mbf{x},o,s \r }{1+ \lambda \hat{G}_{0}\l o,o ,s \r} = \frac{\lambda }{s^{2}}\l 1+ \lambda \hat{G}_{0}\l o,o ,s \r \r^{-1}.
\end{equation}
Let us define the Laplacian $\Delta$ to have eigenvalues $-\epsilon_{\mbf{k}}$ with $\epsilon_{\mbf{k}}\geq 0$, then 
$\sum_{\mbf{x}\in \Lambda}\hat{G}_{0}\l \mbf{x},o,s\r  = s^{-1}$.
Now, we evaluate 
\begin{eqnarray}\label{eq:lattice_gf}
    \hat{G}_{0}\l o, o, s \r &=& \int \dbar^{2}\mbf{k} \,  \frac{1}{4-2\cos\l k_{x}\r - 2\cos\l k_{y}\r+s} 
    = \frac{1}{2\pi}\frac{4}{4+s}K\l\frac{4}{4+s}\r
\end{eqnarray}
where $K$ is a complete elliptic integral of the first kind. Putting everything together, we get
\begin{equation}\label{eq:N_count_final_laplace}
    \hat{\mc{N}} = \lb s^{2}\l \frac{1}{\lambda } + \frac{1}{2\pi}\frac{4}{4+s}K\l\frac{4}{4+s}\r\r\rb^{-1}.
\end{equation}

Finally, we can bound the occupation in terms of the Laplace transform, using the relation
$\hat{\mc{N}}\l s \r  \geq \mc{N}\l T \r \int_{T}^{\infty} dt \ e^{-st} =  \frac{\mc{N}\l T \r}{s}e^{-sT}$,
where we rely on the conditions that $\mc{N}$ is positive and monotonic. $K\l 1 - x \r = \frac{1}{2}\lv \ln{x}\rv + O(1)$ for $x \ll 1$ \cite{stack_exchange_K_expansion,DLMF_elliptic}, so
\begin{equation}
     \mc{N}\l T \r \leq \frac{\lambda Te^{c}}{c\l 1 + \frac{\lambda }{2\pi}\frac{4T}{4T+c}K\l\frac{4T}{4T+c}\r\r} \sim \frac{\l 4\pi \r T}{\ln{T}}
\end{equation}
for $s = c/T$. The RMS coherence is then bounded by the survival probability $\mc{P}\l T \r \gtrsim \exp\l -4 \pi  \ln\l 2 \r \frac{T}{\ln\l T\r} \r$ (note that we use Karamata to excise the factor of $e$ \cite{Feller1971}). 
A similar result holds in one dimension $\mc{P}\l T \r \gtrsim \exp\l - \ln(2)\sqrt{8eT}\r$.

\section{Operator profile, renormalization group, and quasistatic mode}

\subsection{Profile and beta function without noise}
We now calculate the flowing production rate of sampled coins and their profile. To begin, it is useful to define the reaction rate in Laplace space $\hat{\dot{\mc{N}}}\l s \r  =  \lambda s^{-1}\l1+\lambda \hat{G}_{0}\l o, o, s \r\r^{-1}= \lambda\l s^{-1} - \hat{n}\l o , s \r\r$.
Evaluating the self-energy correction, we see $\hat{\Sigma}\l s \r \equiv \hat{G}_{0}\l 0, 0 , s \r  = \Gamma\l 1-\frac{d}{2}\r \l 4\pi \r^{-d/2}s^{\frac{d}{2}-1}$
in arbitrary dimensions. Setting $d=2-\epsilon$, we get a pole which is a symptom of the marginal return property of a random walk in two dimensions. 
The appropriate definition of an effective coupling is $\mu^{2-d}\lambda\l\mu \r = \lambda /\l 1 + \lambda\hat{\Sigma}\l\mu^{2}\r\r$.
Setting $d=2$, we find that $\frac{d \lambda\l\mu\r}{d\ln\l \mu\r}=  \l\lambda\l\mu\r\r^{2}/ 2\pi$ with the renormalization condition $\lambda\l a^{-1}\r = \lambda$ (\textit{i.e.}, we take $\lambda$ to be defined at the lattice scale). At scale $\mu$ this integrates to $\lambda\l \mu \r = 4\pi /\ln\l \frac{e^{4\pi/\lambda}}{\mu^{2}a^{2}}\r$.
 This suggests the definition of a dressed lattice scale $\bar{a} = ae^{-2\pi/\lambda} $.
 The Laplace inversion to get $\mc{N}\l t \r$ is slightly involved: at leading order for $s\ll \bar{a}^{-2}$ the expression for $\lambda\l \mu \r$ yields $\mc{N}\l t \r = \frac{4\pi t}{\ln\l t/\bar{a}^{2}\r}$.

The spatial profile of $\pZ$ operators can be determined by matched asymptotics straightforwardly. We have two dimensionless constants involving $r$: $r/a$ and $r^{2}/t$. In the region where $a\ll r \ll \sqrt{t} $ we only have $r/a$ and the result must be a solution to Laplace's equation with the boundary condition that $n\l r = a, t \r = 1 - 4\pi/\lambda \ln\l t /\bar{a}^{2}\r$. This forces 
\begin{equation}
    n\l r, t  \r = 1 + A\l t/\bar{a}^{2}\r \ln\l r/a\r - \frac{ 4\pi}{\lambda \ln\l t /\bar{a}^{2}\r}.
\end{equation}
Then, we have the far field, where $r \gtrsim \sqrt{t}$. We know that the solution in this region is given by the free Green's function convolved with the time domain injection rate, but note that we must regulate because the rate is ill-defined at the initial time. The rate is slow enough that we can freeze it relative to the dynamics of the heat equation. It yields
\begin{equation}
    \int^{t}_{a^{2}} d\tau \, j\l\tau \r \frac{e^{-r^{2}/4\l t - \tau\r}}{4\pi \l t -  \tau\r} \approx j\l t \r\int^{t}_{a^{2}} d\tau \,  \frac{e^{-r^{2}/4\l t - \tau\r}}{4\pi \l t -  \tau\r} \approx  \frac{j\l t \r}{4\pi }{\rm E}_{1}\l r^{2}/4t \r.
\end{equation}

Now we need to match the solutions, which is achieved using the small argument expansion of ${\rm E}_{1}\l x \r$.  
After matching term by term, we get that $A = -2\l \ln\l t/\bar{a}^{2}\r\r^{-1}$, which forces the outer solution to hold for both regions. Thus, we get 
\begin{equation}
    n\l r,t  \r \approx \frac{{\rm E}_{1}\l r^{2}/4t\r}{\ln\l t/\bar{a}^{2}\r}.
\end{equation}

\subsection{Operator profile and quasistationary rate with noise}
Depolarization attenuates $\pZ$ operators, resetting sampled coins to fresh coins at rate $\gamma$. This breaks the simple exponential relationship between the survival probability and the sampled coin number, but it is effectively restored by recognizing that the probabilistic ``cost'' of a sampled coin comes about from its injection. That is, in the expression $\ket{\mbf{1}} \xrightarrow[]{\mc{B}} \frac{1}{2}\l \ket{\mbf{1}} + \ket{\pZ}\r$ all that matters is the factor of $1/2$ which multiplies $\ket{\mbf{1}}$, as we take a trace at the end.

Let us define the sampled coin injection rate $j_{\gamma}\l t \r= \lambda \l 1 - n\l o, t \r\r$, which ignores the depolarization resetting sampled coins to fresh ones. 
We get
\begin{equation}\label{eq:finite_noise_convolution_rate}
    j_{\gamma}\l t \r = \lambda \l 1  - \int_{0}^{t}du \ e^{-\gamma u} \Sigma\l u \r j_{\gamma}\l t - u \r\r 
\end{equation}
where $u$ is the lag time and $\Sigma\l t \r = G_{0}\l o,o, t \r$ is the self-energy. 
By the convolution theorem, we can Laplace transform to get
\begin{equation}\label{eq:finite_noise_laplace_rate}
    \hat{j}_{\gamma}\l s \r = \lambda \l 1/s - \hat{\Sigma}\l s+ \gamma \r \hat{j}_{\gamma}\l s \r\r \qquad \implies \qquad s\hat{j}_{\gamma} \l s \r = \frac{\lambda}{1+ \lambda \hat{\Sigma}\l s + \gamma \r} = \lambda \l \sqrt{s + \gamma} \r.
\end{equation}
Now, by the final value theorem, 
we can determine that 
\begin{equation}\label{eq:quasistationary_rate}
    \lim_{t \to \infty} j_{\gamma}\l t \r \equiv j_{\gamma}\l \infty\r = \lim_{s \to 0} \lambda \l \sqrt{s + \gamma}\r = \frac{-4\pi}{\ln\l \gamma \bar{a}^{2}\r}
\end{equation}
for sufficiently small $\gamma$. The final time $\pZ$-profile can be determined by the Green's function injected over all lag times
\begin{equation}
   \lim_{t\to \infty } n\l r , t \r = \lim_{t\to \infty} \int_{0}^{t} du\,  \frac{e^{-\gamma u - r^{2}/4u }}{4\pi u } j_{\gamma}\l t-u \r = j_{\gamma}\l \infty\r \int_{0}^{\infty} du' \,  \frac{e^{- u' - \l \sqrt{\gamma}r\r^{2}/4u' }}{4\pi u' } = \frac{j_{\gamma}\l \infty\r K_{0}\l\sqrt{\gamma } r \r}{2\pi} = \frac{-K_{0}\l \sqrt{\gamma } r\r}{\ln\l \sqrt{\gamma }\bar{a}\r}
\end{equation}
where $K_{0}$ is the (order-$0$) modified Bessel function of the second kind \cite{DLMF_bessel}. As per our standard point regulation procedure, below $r = a$, we get $n\l r , \infty \r = 1$ up to a finite-$\gamma$ logarithmic correction.

\section{Mobile coherence estimate}

\subsection{Feynman-Jensen polaron}
The first step is to recall that the ``action'' (Onsager-Machlup functional) for the static system at $\gamma = 0 $ is the production rate of sampled coins, $j\l t \r$ as defined in \autoref{eq:finite_noise_convolution_rate}. Instead of our previous reaction diffusion equation, we now pick a specific path of the system coherence within the bath, which we call $\mbf{X}\l t \r$ and define the rate at time $t$ as $j_{\mbf{X}}\l t \r$, which is emitted at position $\mbf{X}\l t\r$. This imposes the equation $j_{\mbf{X}}\l t \r   =  \lambda \l 1 - \int_{0}^{t} du\,   G\l   \mbf{X}\l t \r - \mbf{X}\l t - u\r,u \r\,  j_{\mbf X}\l t-u \r\r$ (here and henceforth we drop the subscript $0$ for the free Green's function), which states
is that a coin sampled at time $t-u$ can recur and block the production of a new sampled coin at time $t$. At a fixed $\mbf{X}\l t \r$, $\mc{P}_{\mbf{X}}\l T \r \geq \exp\l - \ln 2 \int_{0}^{T} dt \, j_{\mbf{X}}\l t\r\r$. To let the coherence wander, we introduce its bare kinetics back by defining the mobile survival probability
\begin{equation}\label{eq:mobile_path_int}
    \mc{P}_{M}\l T \r =\mc{Z}_{M}^{-1} \int \mc{D}\mbf{X} \exp\l - \int_{0}^{T} dt \, \ln 2 \ j_{\mbf{X}}\l t \r  + \frac{1}{4} \dot{\mbf{X}}^{2}\r \qquad {\rm where} \qquad \mc{Z}_{M}\equiv \int\mc{D}\mbf{X} \exp\l - \frac{1}{4}\int_{0}^{T}dt\ \dot{\mbf{X}}^{2}\r .
\end{equation}

The system coherence will form a polaron excitation with its dressing of $\pZ$ operators. We can make this into a variational calculation by introducing a trial action. Inspired by the Ornstein-Uhlenbeck process, wherein a walker diffuses freely up to a lengthscale $\ell$ at which it becomes confined, we choose the action (OM functional) $\frac{1}{4D}\dot{\mbf{X}}^{2} + \frac{D}{4\ell^{4}} \mbf{X}^{2}$ where $D=1$ is fixed by needing to match the bare diffusion constant of the coherence at very early times (before it ``realizes'' it is confined). The confining lengthscale is, for the noiseless case, weakly time dependent so that we treat it as frozen. For the time being, we freeze the location of the void itself at $\mbf{x} = 0 $ and let the coherence position vary. We will set up this path integral as
\begin{equation}\label{eq:trial_action}
    \langle\  \cdot  \ \rangle_{\rm Tr }  = \mc{Z}_{\rm Tr }^{-1} \int \mc{D}\mbf{X} \l \ \cdot \ \r\exp\l -\frac{1}{4}\int_{0}^{T} dt\, \dot{\mbf{X}}^{2}  + \frac{1}{\ell^{4}}\mbf{X}^{2}\r \qquad {\rm where} \qquad \mc{Z}_{\rm Tr } \equiv \int \mc{D}\mbf{X} \exp\l -\frac{1}{4}\int_{0}^{T} dt\, \dot{\mbf{X}}^{2}  + \frac{1}{\ell^{4}}\mbf{X}^{2}\r .
\end{equation}
At this point, we can adopt the formal inequalities
\begin{equation}\label{eq:polaron_jensen}
    \mc{P}_{M}\l T \r = \frac{\mc{Z}_{\rm Tr }}{\mc{Z}_{M}}\left< \exp\l \int_{0}^{T}dt \ \frac{1}{4\ell^{4}}\mbf{X}^{2} - \ln 2 \ j_{\mbf X}\l t \r\r \right>_{\rm Tr } \geq \exp\l   \left<  \int_{0}^{T} dt \ \frac{1}{4\ell^{4}}\mbf{X}^{2} - \ln 2 \ j_{\mbf X}\l t \r \right>_{\rm Tr } + \ln \mc{Z}_{\rm Tr }/\mc{Z}_{M}\r.
\end{equation}
Our goal will be to evaluate the expectation values in the trial action, where a precise evaluation would yield a formal bound on \autoref{eq:mobile_path_int}. Unfortunately, this cannot be done in closed form and we will need to rely on an approximate solution that drops certain memory effects. 
This approach should be understood as a qualitative sketch of the leading-order physics, and in no way a rigorous bound. %

\subsection{Trial action evaluation and annealed Green's function}
Since the time integral in \autoref{eq:polaron_jensen} is linear, we can evaluate $\left<j_{\mbf{X}}\l t \r\right>_{\rm Tr}$:
\begin{equation}\label{eq:annealing}
    \left<j_{\mbf{X}}\l t\r\right>_{\rm Tr} 
    \approx\lambda  - \lambda \int_{0}^{t}du \, \left<G\l   \mbf{X}\l t \r - \mbf{X}\l t - u\r,u \r \right>_{\rm Tr}\left<j_{\mbf{X}}\l t - u \r \right>_{\rm Tr} 
\end{equation}
where we drop the covariance between the Green's function and the rate. We now compute the ``annealed'' Green's function, which has been averaged across the Ornstein-Uhlenbeck path integral. This can be calculated in Fourier space by a functional completing of the square with source term $\mc{J} = \mbf{k} \lb \delta\l t \r - \delta\l t- u\r\rb$:
\begin{equation}\label{eq:GF_anneal}
     \left<G\l   \mbf{X}\l t \r - \mbf{X}\l t - u\r,u \r \right>_{\rm Tr} = \int \dbar^{2} \mbf{k}\left<\exp\l i\mbf{k}\cdot \l\mbf{X}\l t \r - \mbf{X}\l t - u\r\r\r\right>_{\rm Tr}e^{-\mbf{k}^{2} u }  = \frac{1}{4\pi \l u + \sigma^{2}\l t , u \r\r}
\end{equation}
with $\sigma^{2}\l t, u \r = \frac{1}{4}\left<\mbf{X}^{2}\l t\r + \mbf{X}^{2}\l t-u \r - 2 \mbf{X}\l t \r \cdot \mbf{X}\l t - u \r\right>_{\rm Tr}$.
 We leave the boundary conditions implicit in this computation as they are not important.

One can then straightforwardly compute the covariance:
$\left<X_{i}\l t \r X_{j}\l t'\r\right>_{\rm Tr}= \ell^{2}\l e^{ - \lv t-t'\rv/\ell^{2} } - e^{-\l t+t'\r/\ell^{2}}\r\delta_{i,j}$.
Simplifying down $\sigma^{2}\l t, u\r$, it can be split into two parts 
\begin{equation}
    \sigma^{2}\l t , u \r = \ell^{2}\lb \underbrace{1 - e^{-u/\ell^{2}}}_{\rm autocorrelation} - \underbrace{\frac{e^{-2t/\ell^{2}}}{2}\l e^{u/\ell^{2}} -1 \r^{2}}_{\rm memory \  of \  initial \  conditions}\rb \approx \ell^{2} \l 1 - e^{-u/\ell^{2}}\r \ \ \ {\rm for \ large   \ }t/\ell^{2} > u/\ell^{2} , 
\end{equation}
representing the autocorrelation of the coherence position with itself and its memory of its initial conditions at $t=0$. 
Notating the average over the trial action by $\bar{\cdot}$, we Laplace transform \autoref{eq:annealing} to get 
\begin{equation}\label{eq:annealed_laplace_rd}
    \hat{\bar{j}}\l s\r \approx \lambda/s -\lambda \int_{0}^{\infty} dt \int_{0}^{t} du \  e^{-st}  \bar{G}\l u , t \r \bar{j}\l t-u\r \approx \lambda /s - \lambda\hat{\bar{\Sigma}}\l s \r \hat{\bar{j}}\l s \r \qquad \implies \qquad  \hat{\bar{j}}\l s \r \approx \frac{\lambda}{s\l 1 + \lambda \hat{\bar{\Sigma}}\l s \r\r}.
\end{equation}
The approximation requires some explanation: we begin with $\bar{G}\l u , t \r = 1/4\pi\l u + \sigma^{2}\l t , u \r\r$. The only $t$ dependent part of this expression is the memory of the initial conditions, which for late enough times only matters for $u\sim t$. In this regime, $\sigma^{2}\l t, u \r$ becomes a small correction to $u$ itself if $t/\ell^{2}$ is large and therefore we drop it, setting $\sigma^{2}\l t, u \r \approx \sigma^{2} \l u \r \equiv \ell^{2}\l 1 - e^{-u/\ell^{2}}\r$. This carries into the definition $\bar{\Sigma}\l u \r \equiv 1/4\pi \l u + \sigma^{2}\l u \r\r$ as it appears in \autoref{eq:annealed_laplace_rd}. Now, the key integral is convolutional in form, and we can simplify as
\begin{equation}\label{eq:mobile_dyson_fixed_polaron}
    \int_{0}^{\infty} dt \int_{0}^{t} du \  e^{-st}  \bar{\Sigma}\l u \r   \bar{j}\l t-u\r = \int_{0}^{\infty}du \ e^{-su}\bar{\Sigma}\l u \r \int_{u}^{\infty} dt \ e^{-s\l t - u \r} \bar{j}\l t - u \r  = \hat{\bar{\Sigma}}\l s \r \hat{\bar{j}}\l s \r.
\end{equation}
We will proceed towards a picture of the dephasing $\beta$ function where we leave $\ell$ undetermined before calculating it variationally in the next section.

\subsection{Dephasing beta function and confinement lengthscale}\label{eq:polaron_lengthscale}

Defining $\lambda\l \mu \r = \l 1/\lambda + \hat{\bar{\Sigma}}\l \mu^{2} \r\r^{-1}$, one can show that 
\begin{equation}\label{eq:window_avg}
    \frac{d\lambda\l\mu\r}{d\ln \mu} = \frac{\lambda^{2}\l\mu \r}{2\pi} f\l\mu\r \qquad {\rm where }\qquad f\l \mu \r = 4\pi \mu^{2}\int_{0}^{\infty } du \ e^{-\mu^{2} u } u \bar{\Sigma}\l u \r = \int_{0}^{\infty}du \ \frac{\mu^{2}e^{-\mu^{2}u }}{1 + \sigma^{2}\l u \r / u }.
\end{equation}
$f\l\mu \r$ has the interpretation of an average of $4\pi u\bar{\Sigma}\l u \r$ over a region cut off by $u\sim 1/\mu^{2}$. The $\beta$ function will have a crossover at scale $\mu \sim 1/\ell$, so it is useful to examine the two limits of $f\l\mu \r$ in which $\mu\ell \gg 1 $ and $\mu\ell  \ll 1 $. We begin with $\mu\ell \gg 1 $: the integral is dominated by $ u \ll \ell^{2}$ so we expand $\sigma^{2}\l u\r \approx \ell^{2} \l 1 - 1 + u /\ell^{2}-\frac{1}{2} u^{2} /\ell^{4} \r = u -\frac{1}{2}u^{2}/\ell^{2} $ and therefore we get $f\l\mu \r  \approx \frac{1}{2}\l 1 + 1/4\l \mu\ell\r^{2}\r$.
For the opposite regime in which $\mu\ell \ll 1$, the integral is dominated by $u \gg \ell^{2}$ so that $\sigma^{2}\l u \r\approx \ell^{2} $ and thus we get $f\l\mu\r \approx 1 + 2\l\mu\ell\r^{2}\ln\l \mu \ell\r$.
For our purposes, we will adopt the crude approximation that $f\l \mu \r = 1/2$ for $\mu \geq 1/\ell$ and $f\l \mu\r = 1$ for $\mu < 1/\ell$. Integrating the $\beta$ function under this approximation yields
\begin{equation}\label{eq:mobile_beta_fixed_polaron}
    \lambda\l \mu \r = \frac{\lambda}{1 + \frac{\lambda}{4\pi}g\l\mu \r} \qquad {\rm where}\qquad g\l \mu \r = \ln\l 1 / \mu a\r + \Theta\l 1/\ell - \mu \r\ln\l 1/ \mu\ell\r.
\end{equation}
This rate has a straightforward physical interpretation: initially the coherence will wander freely, and in its rest frame this will look like a doubled diffusion constant. This halves the $\beta$ function. Once we reach a timescale on which the coherence ``sees'' it is confined (\textit{i.e.}, when $t\sim \ell^{2}$), it will restore the static coherence flow. This can be understood in terms of the profile: as the coherence explores a lengthscale $\ell$, this region saturates and the $\beta$ function returns to its normal flow. The core region $r\leq \bar{a}$ is then replaced by an enlarged region $r\leq \sqrt{\bar{a}^{2}\ell/a}$, roughly the geometric mean of the confining lengthscale and the regulator (up to matching constants). This changes the matched asymptotics solution so that it takes on the profile $n\l r , t \r = \frac{E_{1}\l r^{2}/4 t\r}{\ln\l at /\bar{a}^{2} \ell\r}$
at times $t \gg \ell^{2}$.

We will now variationally estimate $\ell$: the final step to evaluate the right-hand side of \autoref{eq:polaron_jensen} is to compute the ratio of partition functions. We evaluate the Ornstein-Uhlenbeck partition function first: $\mc{Z}_{\rm Tr } = \prod_{n} \frac{4\pi}{\omega^{2}_{n}+ \ell^{-4}} $, and
we can recover $\mc{Z}_{M}$ by sending $\ell^{-4}\to 0$. Then, we evaluate
\begin{equation}\label{eq:partition_function_ratio}
    \ln\frac{\mc{Z}_{\rm Tr }}{\mc{Z}_{M}} = \sum_{n}\ln\l \frac{\omega^{2}_{n}}{\omega^{2}_{n} + \ell^{-4}}\r =\frac{T}{2\pi} \sum_{n}\frac{2\pi}{T} \ln\l \frac{\omega^{2}_{n}}{\omega^{2}_{n} + \ell^{-4}} \r \simeq \frac{T}{2\pi \ell^{2}}\int_{-\infty}^{\infty} d\omega\ell^{2}\,  \ln\l\frac{\l\omega \ell^{2}\r^{2}}{1+\l\omega \ell^{2}\r^{2}}\r = -T/\ell^{2}.
\end{equation}
We recall that $\left<\lv \mbf{X}\l t \r\rv^{2}\right>_{\rm Tr}= 2 \ell^{2}\l 1 - e^{-2t/\ell^{2}} \r$, so that the full expression for the Onsager-Machlup functional evaluated in the trial action at times $t>\ell^{2}$ is 
\begin{equation}
    \left< -\frac{1}{4\ell^{4}}\mbf{X}^{2} + \ln 2 \ j_{\mbf X}\l t \r \right>_{\rm Tr } - \frac{1}{T}\ln \mc{Z}_{\rm Tr }/\mc{Z}_{M}  =   -\frac{1}{2\ell^{2}} + \frac{\ln 2 \ 4\pi}{\ln\l a t /\ell\bar{a}^{2}\r}  + \frac{1}{\ell^{2}} = \frac{1}{2\ell^{2}} + \frac{\ln 2 \ 4\pi}{\ln\l a t /\ell\bar{a}^{2}\r}.
\end{equation}
Optimizing on $\ell$, we find $\ell = \l 4\pi \ln 2\r^{-1/2} W\l c_{t} \r \approx  \l 4\pi \ln 2\r^{-1/2} \ln\l \frac{c_{t}}{ \ln\l c_{t} \r} \r$ where $c_{t} = \sqrt{4\pi \ln 2 } \, at/\bar{a}^{2} $. In the noiseless case, the motion of the polaron cannot be accounted for in a controlled manner by a boost, and so to gain further insight we proceed on to the weak noise case.

\subsection{Polaron with noise} 
Much of the previous infrastructure carries over without difficulty once we add depolarizing noise. In addition to noise, we boost the frame in which the coherence is localized. This allows us to determine the mass of the polaron. We denote our coherence location by $\mbf{X}\l t \r = \mbf{v}t + \mbf{Y}\l t \r$, where $\mbf{Y}$ is a fluctuating coordinate that we average over as part of the Ornstein-Uhlenbeck process. The coherence action in \autoref{eq:trial_action} is modified to 
$\frac{1}{4\ell^{4}}\l \mbf{X} - \mbf{v}t\r^{2} + \frac{1}{4}\l\dot{\mbf{Y}} + \mbf{v}\r^{2} = \frac{1}{4\ell^{4}}\mbf{Y}^{2}+ \frac{1}{4}\dot{\mbf{Y}}^{2} + \frac{1}{2}\mbf{v} \cdot \dot{\mbf{Y}} + \frac{\mbf{v}^{2}}{ 4 }$.
Per the last section, $\frac{1}{4\ell^{4}}\mbf{Y}^{2}+ \frac{1}{4}\dot{\mbf{Y}}^{2}$ is the trial action over which we will average. The only new term in the coherence action that survives the evaluation $\left< \cdot \right>_{\rm Tr}$ is $\mbf{v}^{2}/4$, since $\dot{\mbf{Y}}$ vanishes.

We now evaluate the annealed Green's function at two different arguments, one for the rate and the other for the profile. To determine the rate, we want to calculate $\bar{\Sigma}_{\gamma,\mbf{v}}\l u \r = \left<G_{\gamma}\l\mbf{X}\l t \r - \mbf{X}\l t - u \r, u \r \right>_{\rm Tr}$, which goes as follows (we start from the Fourier transform in \autoref{eq:GF_anneal}):
\begin{equation}\label{eq:quasistationary_rate_anneal}
    \bar{\Sigma}_{\gamma,\mbf{v}}\l u \r  =  e^{ - \gamma u }\left<\int \dbar^{2} \mbf{k} \  e^{- \mbf{k}^{2} u  + i\mbf{k} \cdot \lb \mbf{X}\l t \r - \mbf{X}\l t - u \r\rb}\right>_{\rm Tr}  = \frac{\exp \l -u\l \frac{\mbf{v}^{2}}{4\lb 1 + \sigma^{2}\l u \r / u \rb} + \gamma \r\r}{4\pi u \lb 1 + \sigma^{2}\l u\r/ u \rb}.
\end{equation}
We can simplify $\sigma^{2}\l t, u\r \to \sigma^{2}\l u \r = \ell^{2}\l 1 - e^{-u/\ell^{2}}\r$ at an exact level since we want to consider the quasistationary state, where memory of the initial conditions vanishes. For the quasistationary profile, we would like to evaluate the Green's function in the frame of the moving polaron: $\bar{G}_{\gamma}\l\mbf{y}_{\rm P }, u \r = \left<G_{\gamma}\l \mbf{y}_{\rm P } + u\mbf{v} - \mbf{Y}\l t - u\r , u\r\right>_{\rm Tr}$ where $\mbf{y}_{\rm P}$ is the polaron coordinate in the boosted frame $\mbf{v}t$. This is calculated
\begin{equation}\label{eq:quasistationary_profile_anneal}
    \bar{G}_{\gamma}\l \mbf{y}_{\rm P}, u \r = e^{-\gamma u }\left<\int\dbar^{2}\mbf{k}  \ e^{-\mbf{k}^{2}u + i \mbf{k} \cdot \lb u \mbf{v} + \mbf{y}_{\rm P } - \mbf{Y}\l t - u \r\rb} \right>_{\rm Tr}  = \frac{\exp\l -\gamma u - \frac{\l u\mbf{v} + \mbf{y}_{\rm P } \r^{2}}{4\lb u + \frac{1}{2}\ell^{2}\l 1 - e^{-2\l t - u \r/\ell^{2}}\r\rb} \r}{4\pi \lb u + \frac{1}{2}\ell^{2}\l 1 - e ^{-2\l t - u \r/\ell^{2}}\r\rb}.
\end{equation}

Now, we evaluate the rate, which requires the Laplace transform of $\bar{\Sigma}_{\gamma, \mbf{v}}\l u \r$. We adopt a broadly similar approximation to \autoref{eq:mobile_beta_fixed_polaron}, where we explicitly separate out the lag variable regimes in which the dephasing rate flows at its halved and full rates. This yields (in terms of $x = u /\ell^{2}$)
\begin{equation}\label{eq:mobile_anneal_laplace_rate}
    \hat{\bar{\Sigma}}_{\gamma,\mbf{v}}\l s \r = \int_{a^{2}}^{\infty} du \ \frac{e^{-u\l \frac{\mbf{v}^{2}}{4\lb 1 + \sigma^{2}\l u \r / u \rb} + \gamma + s \r}}{4\pi u \lb 1 + \sigma^{2}\l u\r/ u \rb} \approx \frac{\ln\l \ell^{2}/ a^{2}\r}{8\pi} + \frac{1}{4\pi}{\rm E}_{1}\l \ell^{2}\l \gamma + s + \mbf{v}^{2}/4\r\r \approx \frac{1}{4\pi}\ln\l \frac{a}{\ell} \frac{1}{a^{2}\l \gamma + s + \mbf{v}^{2}/4\r}\r
\end{equation}
Here we assume that $ \mbf{v}^{2}\ll \gamma \ll \ell^{-2} $, with $\ell$ expected to scale as $-\ln\l\gamma \r$ by associating $t\sim \gamma^{-1}$ and comparing to the noiseless case (the intuition is borne out by the full calculation). In the first of the two terms, this pushes $\l 1 - e^{-x}\r/x \approx 1 $. In the second, $\l 1 - e^{-x}\r/x \approx 0$. After rearranging the rate equation in the same sense as \autoref{eq:mobile_dyson_fixed_polaron}, we get
\begin{equation}\label{eq:mobile_dyson_boosted}
    \hat{\bar{j}}_{\gamma, \mbf{v}}\l s \r = \frac{1/s}{1/\lambda + \hat{\bar{\Sigma}}_{ \gamma, \mbf{v} }\l s \r} 
    \qquad \xrightarrow[]{\rm FVT} \qquad 
    \bar{j}_{\gamma, \mbf{v}}\l \infty \r = \frac{-4\pi}{\ln\l  \ell \bar{a}^{2} \l \gamma + \mbf{v}^{2}/4\r/a\r} 
\end{equation}
by the Final Value Theorem (FVT) where $\bar{j}_{\gamma , \mbf{v}}\l \infty\r$ is the infinite time rate (the quasistationary state eigenvalue). Now we can straightforwardly compute the coherence's localization lengthscale within the polaron:
\begin{equation}\label{eq:mobile_noisy_localization_scale}
    0 = \partial_{\ell}\l \frac{1}{4}\mbf{v}^{2}+\frac{1}{2\ell^{2}} + \ln 2 \, \bar{j}_{\gamma, \mbf{v}}\l \infty\r\r   = -\ell^{-3} + \frac{\ln 2 }{4\pi \ell} \l \bar{j}_{\gamma, \mbf{v}}\l \infty \r\r^{2}  \quad \implies \quad \ell = \frac{W\l c_{\gamma, \mbf{v}}\r}{\sqrt{4\pi \ln 2 }}%
\end{equation}
where $c_{\gamma, \mbf{v} } = \sqrt{4\pi\ln 2 } \, a/\bar{a}^{2}\l \gamma + \mbf{v}^{2}/4\r$ in direct analogy to the noiseless case. Using this optimum in $\ell$, we can then expand the action in $\mbf{v}$ to find the polaron mass (one might be concerned about the chain rule contribution from $\ell$, but the derivative has to disappear since we have already optimized):
\begin{equation}\label{eq:polaron_mass_expansion}
    m_{\rm P}= 2\frac{\partial}{\partial\mbf{v}^{2}}  \left. \l \frac{1}{4}\mbf{v}^{2}+\frac{1}{2\ell^{2}} + \ln 2 \ \bar{j}_{\gamma, \mbf{v}}\l \infty\r\r\rv_{\mbf{v} = 0 } = \frac{1}{2}\l 1+ \frac{\ln 2 }{4\pi \gamma } \l \bar{j}_{\gamma, \mbf{v}}\l \infty\r\r^{2}\r  = \frac{1}{2 }\l 1 + 1/\gamma \ell^{2}\r.
\end{equation}
We note that in this convention the bare mass is $1/2$, so the first term of $m_{\rm P}$ accounts for it (and the latter rescales to $1/\gamma \ell^{2}$). Physically, the final result that the additional mass of the dressing is the squared ratio of the dressing lengthscale (recall it is $\gamma^{-1/2}$) to the wandering scale is almost tautological. $\gamma^{-1/2}$ is a lengthscale inherited from the timescale $\gamma^{-1}$ on which the dressing surrounding the coherence renews ($\gamma^{-1/2}$ as a lengthscale is then forced by diffusion). In this time the bound coherence wanders $\ell$. Since the dressing resets, the polaron can be thought of as moving a distance $\ell$ in a time $\gamma^{-1}$, which sets its effective diffusion constant (or inverse mass) to $\ell^{2}\gamma$. Finally, the profile of the polaron in its own frame can be computed straightforwardly by integrating $\bar{G}_{\gamma}\l \mbf{y}_{\rm P}, u\r$ across all lag times $u$:
\begin{equation}\label{eq:boosted_polaron_profile}
    n_{\infty}\l \mbf{x} \r =\bar{j}_{\gamma, \mbf{v}}\l \infty\r \int du \frac{\exp\l -\gamma u - \frac{\l u\mbf{v} + \mbf{x}\r^{2}}{4\l u + \frac{1}{2}\ell^{2}\r} \r}{4\pi \l u + \frac{1}{2}\ell^{2}\r} \approx \frac{\bar{j}_{\gamma, \mbf{v}}\l \infty\r e^{-\mbf{v}\cdot \mbf{x}/2}}{2\pi} K_{0}\l \sqrt{\gamma + \mbf{v}^{2}/4}\, \lv \mbf{x} \rv \r
\end{equation}
where $r = \left| \mbf{x}\right|$ and we assume $r\gg \ell$ so that we are outside of the saturated interior region (again we invoke the integral form of the Bessel function \cite{DLMF_bessel}). This forces the dominant lag times for $r\gg \ell$ to be $u\gg\ell^{2}$ because the integral is otherwise cut off by its exponent. Thus we discard the term involving $\ell^{2}$ in \autoref{eq:quasistationary_profile_anneal}. In line with the rate, the profile closely matches previous results on the static quasistationary state with a core region set by the coherence's wandering scale and an additional skew coming from the motion of the polaron, which compresses the leading side and splays out the trailing side.

\section{Void profile via Macroscopic Fluctuation Theory}

\subsection{Setup}
Now, assuming the existence of an appropriate large deviations principle, we can estimate rates in Macroscopic Fluctuation Theory (MFT). The Martin-Siggia-Rose (MSR) Lagrangian density for the SSEP with depolarization and the bath \cite{Tailleur_2008} is 
\begin{equation}
    \mathcal{L} = \dot{n}m - \frac{\sigma\l n \r}{2}\l \grad m\r^{2} + \l \grad m\r\cdot \l\grad n\r + \gamma n - \mathcal{H}_{\mc{B}}\lb n_{o}, m_{o}\rb
\end{equation}
where $n\l\mbf{x}, t \r$ is the imbalance density (density of $\pZ$ operators) and $m\l\mbf{x},t\r$ is its corresponding response field ($\sigma\l n \r = 2n \l 1 - n \r$ is the fluid mobility). The bath term, $\mathcal{H}_{\mc{B}}\lb n_{o}, m_{o}\rb = \frac{\lambda}{2}\lb n\l e^{-m}-1 \r + \l 1 - n \r \l e^{m} - 1 \r\rb$ will effectively impose a constraint:
$n_{o} = \l 1+e^{-m_{o}} \r^{-1}$%
to leading log order (alternatively, the bare coupling $\lambda$ can be made large). We also desire that $\partial_{n_{o}}\mc{H}_{\mc{B}} = \partial_{m_{o}}\mc{H}_{\mc{B}} = 0 $ so that the equations of motion stay well defined if $\lambda$ is taken large. This imposes the compatible equations $\frac{\partial \mc{H}_{\mc{B}}}{\partial n_{o}} =  - \lambda \sinh\l m_{o}\r$ and $\frac{\partial \mc{H}_{\mc{B}}}{\partial m_{o}}= \lambda \frac{e^{m_{o}}}{2} - \lambda n_{o} \cosh \l m_{o} \r$,
which uniquely identify $n_{o} = 1/2$ and $m_{o} = 0 $. We will also expand the bath slightly over a disk of radius $a$ to UV regulate the source and give it finite capacity, so $n\l r\leq a \r = 1/2$ and $m\l r\leq a \r = 0 $. The equations of motion with the bath term converted to a constraint are
\begin{eqnarray}\label{eq:MFT_saddle}
    -\dot{m}&=& \frac{\sigma'\l n \r}{2} \l\grad m \r^{2}+\Delta m - \gamma \nonumber \\
    \dot{n} &=& \grad\cdot\l \grad n  - \sigma\l n \r \grad m \r .
\end{eqnarray}

\subsection{2D aging optimal imbalance profile}
For the noiseless aging profile, we can leverage the mapping between the SSEP and the ferromagnetic Heisenberg model. A convenient choice are coherent state variables (which coincide up to the curvature of $S^{2}$ with Cole-Hopf variables). They are defined $w = \frac{n}{1-n}e^{-m } = \tan\l \theta/2 \r e^{i\varphi}$ and $\bar{w} = e^{m} =\tan\l \theta /2\r e^{-i\varphi}$
After a tedious calculation, the saddle equations (\autoref{eq:MFT_saddle}) split:
\begin{eqnarray}\label{eq:stereographic_saddle_eqm}
        \dot{w} = \Delta w - \frac{2\bar{w} \l \vec{\nabla} w\r^{2}}{1 + w \bar{w}} \qquad {\rm and} \qquad - \dot{\bar{w}} = \Delta \bar{w} - \frac{2w\l \vec{\nabla}\bar{w}\r^{2}}{ 1+ w\bar{w}}.
\end{eqnarray}
In these variables $n= w\bar{w}/ \l 1 + w \bar{w}\r$. The boundary conditions are $n\l x , 0\r = n\l x , T\r=0$ and the most natural way to enforce this is with $w\l x , 0\r = 0 $ and $\bar{w}\l x , T\r = 0 $. For $0<t<T$, we enforce $w\l r<a, t  \r = \bar{w} = 1$, which correctly sets $n=1/2$ and $m = 0 $ on our regulated region around the origin. Thus, we can think of \autoref{eq:stereographic_saddle_eqm} as a forward and backward heat equation with a geometric correction term and a source of unspecified but slowly varying rate, $J\l t\r$ ($J\l t \r$ is a similar object to $j\l t \r$, but denotes injection of $\pZ$'s rather than sampled coins).

Working in the far field (defined by $n\ll 1 $) where the higher order terms in \autoref{eq:stereographic_saddle_eqm} are unimportant, we solve with the heat kernel:
\begin{equation}
    w\l r,t \r = \int_{0}^{t}du \frac{J\l t- u \r e^{-r^{2}/4u}}{4\pi u } \approx  \frac{J\l t\r}{4\pi }E_{1}\l r^{2}/ 4 t \r.
\end{equation}
Here, we have frozen the logarithmically varying $J\l t \r$, which is valid to leading log order. In the near field, defined by $r\ll \sqrt{t}$, we can use the small argument expansion of $E_{1}$ to see that the leading spatial dependence, $J\l t \r\ln\l 4t/r^{2}\r$, satisfies Laplace's equation. This is a consequence of the fact that this region saturates and carries little time dependence, leading us to the approximation $w = \bar{w}$.

Within this approximation, it is convenient to change to angular coordinates, $\theta$, where our equation of motion (after another tedious calculation) becomes $\Delta \theta = 0$
This is solved by $A\ln\l B /r\r$ with the boundary conditions enforcing $\theta\l r \r = \frac{\pi}{2}\frac{\ln\l B/r^{2}\r}{\ln\l B/a^{2}\r}$. Formally, the near field solutions and far field solutions can be made to overlap at asymptotically late times (this should be understood as essentially a mathematical statement), from which $J\l t \r$ can be determined (as well as $B$). We find that $J\l t \r = \pi^{2}/\ln\l 4te^{-\gamma_{E}}/a^{2}\r$. In general, there is no uniform closed form solution except for intermediate times ($t$ comparable to $T/2$) where one can write 
$\theta\l r, t\r = \frac{\pi}{2}\frac{E_{1}\l r^{2}/4t\r}{\ln\l 4te^{-\gamma_{E}}/a^{2}\r}$.
The far field is subleading, and it is straightforward to simply evaluate the $\l \partial_{r}\theta\r^{2}$ term completely 
\begin{equation}
    \mu  \simeq\frac{1}{4}\int dr \, 2\pi r \l \partial_{r}\theta\r^{2} \simeq \frac{\pi^{3}}{4\ln\l t /a^{2}\r}
\end{equation}
at leading log order.

\subsection{2D static optimal imbalance profile}
For the static saddle, we can recognize that the currents in the quasi-stationary state disappear. The MSR response field, 
can be written $m = - i \varphi + \frac{1}{2}\l \ln \l n \r - \ln\l1-n \r\r $, in terms of the $\mathbb{C}{\textrm P}^{1}$ variable $\varphi$ and density $\frac{1}{2}\l 1-\cos\l\theta\l\mbf{x},t\r \r \r =  n\l\mbf{x}, t\r $. The time reversal antisymmetric part is a driving term and the time reversal symmetric part is the equilibrium restoring force. 
The gradient then satisfies $\grad m = -i\grad\varphi + \frac{1}{\sigma\l n \r}\grad n $ and so we get $0 = \grad \cdot \l  \sigma\l n\r \grad \varphi\r$, which is trivially solved by $\varphi = c $. Substituting $ m = \frac{1}{2}\l\ln \l n \r - \ln\l 1-n \r \r$,  we arrive at the result
$\Delta \theta = \gamma \sin\l \theta \r$ after a tedious calculation, 
which is just the time-independent Sine-Gordon equation. In one dimension, it has the famous solution
$\theta\l x \r = 4 \arctan\l  \tan\l \pi /8\r e^{-\gamma^{1/2} \lv x\rv }\r$
with $\tan\l \pi/8\r$ fixed by $\theta\l 0 \r = \pi/2$.

In two dimensions, it is not integrable. Instead, we use the boundary condition $\theta\l a \r  = \pi/2$ and linearize. Using $z = r\gamma^{1/2}$, one gets 
    $0 = \lb z^{2}\partial_{z}^{2}  + z\partial_{z}-z^{2}\rb \theta, $
which is recognizable as a modified Bessel equation. 
Thus by demand of our disk boundary conditions and by $\theta\l r\to \infty \r = 0 $, the linearized equation yields
    $\theta\l z\r = \frac{\pi K_{0}\l z\r}{2K_{0}\l a\gamma^{1/2} \r}$.
Finally, we estimate the QSS (quasistationary state) eigenvalue. It is easiest to do this in the $\mathbb{C}{\textrm P}^{1}$ variables, where the action is very simple: 
\begin{equation}
    \mu_{\gamma} = \int d^{2}x \, \frac{1}{4}\l \grad \theta\r^{2} + \gamma \sin^{2}\l \theta/2\r
    = 2\pi \int_{a\gamma^{1/2}}^{\infty} dz \, z\l \frac{1}{4}\l \partial_{z}\theta\r^{2} + \sin^{2}\l\theta/2\r\r
    \simeq \frac{-\pi^{3}}{8\ln\l a \gamma^{1/2}\r} 
\end{equation}
at leading log order, matching the aging case with $t\to \gamma^{-1}$.

\subsection{Quantum corrections and two-replica model}\label{sect:Substochastic}
In a previous work \cite{McCulloch26_2}, we argued that the gradient-square suppression of coherence pair formation (the production of a $\sigma^+$ and $\sigma^{-}$ together) \cite{Khemani_2018,von_Keyserlingk_2018,von_Keyserlingk_2022} makes their contribution as corrections to the hydrodynamics irrelevant. This is because the propagator of such pairs has a timescale and is short-lived relative to the hydrodynamics. The creation of pairs that contribute to the hydrodynamics happens, essentially at coincident points. As a consequence corrections from the coherence pair production matrix elements are expected to scale as $\l \partial_{r}\rho\r^{4}$, with $\rho$ the density.

Previously our argument for the validity of this substochastic approximation, in which coherence pairs are dropped, hinged on power counting: in $1d$ they are manifestly irrelevant. Here we quickly evaluate the contribution of these terms, which scale as $\l \partial_{r} \theta \r^{4}$, in $2d$ where they are marginal in the hydrodynamic limit. For the aging saddle we have
\begin{equation}
    \delta\mu \simeq \frac{1}{4}\int_{a}^{\infty}dr\, 2\pi r \l \partial_{r} \frac{\pi}{2}\frac{E_{1}\l r^{2}/4t\r}{\ln\l 4te^{-\gamma_{E}}/a^{2}\r}\r^{4} \simeq \frac{\pi^{5}}{4a^{2}\l \ln\l4te^{-\gamma_{E}}/a^{2} \r\r^{4}}
\end{equation}
at leading log order for large $t$. Following the same logic as the previous section, the far field of the stationary saddle is only allowed to contribute to the QSS eigenvalue as $\l \ln \l a \gamma^{1/2}\r\r^{-4}$. The near field scales
\begin{equation}
    \delta\mu_{\gamma} \simeq \frac{1}{4}\int_{a}^{\gamma^{-1/2}} dr \, 2\pi r \l \partial_{r} \frac{\pi}{2}\frac{\ln \l r \gamma^{1/2}\r}{\ln\l a\gamma^{1/2}\r}\r^{4}   = \frac{\pi^{5}\l  a^{-2} - \gamma\r}{4 \l \ln\l a^{2} \gamma\r\r^{4}}.
\end{equation}
Both cases are near field, lattice-scale dominated, contributing with log suppressed scaling. The constant prefactors appearing in these expressions should not be understood as exact in any sense.

\subsection{Comment on density variables and imbalance variables}
The above field theory calculations use the $\mbf{Z}$ and $\mbf{1}$ basis in conjunction with the $SU(2)$ invariance of the SSEP. Here we will show how this invariance is made manifest in the field theory language and convert the $\mbf{Z}$ and $\mbf{1}$ basis results back to population-basis (\textit{i.e.}, real conditioned densities). Using the coherent state path integral representation, the coherent state/Doi-Peliti ``density matrix'' is written
\begin{eqnarray}
    && \frac{1}{1+ w\bar{w}}
    \begin{pmatrix}
        1 & \bar{w} \\
        w & w\bar{w}
    \end{pmatrix}
    = 
    \frac{1}{1+ w\bar{w}} \l \frac{1 + w\bar{w}}{2} +\frac{w + \bar{w}}{2} \pX + \frac{\bar{w} - w }{2}i\pY + \frac{1 - w \bar{w}}{2}\pZ\r  \nonumber \\
    &&\xrightarrow[]{\rm Hadamard} \frac{1}{1 + w\bar{w}} \l \frac{1 + w\bar{w}}{2} + \frac{1 - w\bar{w}}{2} \pX - \frac{\bar{w} - w}{2}i\pY + \frac{w + \bar{w}}{2} \pZ\r
\end{eqnarray}
which takes the density of $\pZ$ operators, $n = \frac{w\bar{w}}{1 + w\bar{w}}$, to the density of $U(1)$ charges, $\rho = \frac{\l 1 + w \r\l 1 + \bar{w}\r}{2\l 1 + w\bar{w}\r}$.

\end{document}